\pdfoutput=1
\documentclass[sigplan,nonacm]{acmart}
\usepackage{amsmath}
\usepackage{threeparttable}
\usepackage{wrapfig}
\usepackage{amsfonts}
\usepackage{array}
\usepackage{textcomp}
\usepackage{stfloats}
\usepackage{url}
\usepackage{verbatim}
\usepackage{graphicx}
\usepackage{makecell}
\usepackage{subcaption}
\usepackage{multirow}
\usepackage[utf8]{inputenc}
\usepackage[T1]{fontenc}
\PassOptionsToPackage{table,xcdraw}{xcolor}
\usepackage{xcolor}
\usepackage{acronym}
\usepackage{xspace}
\usepackage[ruled, vlined, linesnumbered]{algorithm2e}
\SetAlgoNlRelativeSize{0}
\usepackage{pgfplots}
\usepackage{tikz}
\usepackage{longtable}
\usepackage{enumitem}
\usepackage{float}
\usepackage{needspace}

\newcommand{\highlightnewtext}{1}
\ifnum\highlightnewtext=0

\else

\fi

\newcommand{\ourtoolname}{SelfPace}
\newcommand{\ourtoolshort}{SP}
\def\ourtool{\ourtoolname\xspace}

\usepackage[htt]{hyphenat}
\let\oldunderscore\_
\renewcommand{\_}{\oldunderscore\hspace{0pt}}
\usepackage{microtype}
\pgfplotsset{compat=1.18}
\usepgfplotslibrary{groupplots}
\usepgfplotslibrary{statistics}
\usetikzlibrary{patterns}
\usetikzlibrary{arrows.meta}
\usetikzlibrary{positioning}
\usetikzlibrary{calc}
\usetikzlibrary{shapes.geometric}
\usetikzlibrary{backgrounds}
\usetikzlibrary{fit}
\usetikzlibrary{shapes}
\usetikzlibrary{external}

\AtBeginDocument{%
  }

\renewcommand\footnotetextcopyrightpermission[1]{}

\acmSubmissionID{288}

\begin{document}

\widowpenalty=100000
\setlength{\textfloatsep}{8pt}
\setlength{\floatsep}{8pt}
\setlength{\intextsep}{8pt}
\acrodef{abac}[ABAC]{Attribute-Based Access Control}
\acrodef{ac}[AC]{Access Control}
\acrodef{acl}[ACL]{Access Control List}
\acrodef{ahd}[AHD]{Abnormal Health Detection}
\acrodef{ai}[AI]{Artificial Intelligence}
\acrodef{aks}[AKS]{Azure Kubernetes Service}
\acrodef{alu}[ALU]{Arithmetic Logic Unit}
\acrodef{ann}[ANN]{Artificial Neural Network}
\acrodef{api}[API]{Application Programming Interface}
\acrodef{aws}[AWS]{Amazon Web Services}
\acrodef{bilstm}[Bi\-LSTM]{Bidirectional Long Short-Term Memory}
\acrodef{bmv2}[BMv2]{Behavioral Model version 2}
\acrodef{bpf}[BPF]{Berkeley Packet Filter}
\acrodef{bnn}[BNN]{Binary Neural Network}
\acrodef{bow}[BoW]{Bag-of-Words}
\acrodef{btf}[BTF]{BPF Type Format}
\acrodef{bcc}[BCC]{BPF Compiler Collection}
\acrodef{ca}[CA]{Certificate Authority}
\acrodef{caas}[CaaS]{Container as a Service}
\acrodef{cicd}[CI/CD]{Continuous Integration/Continuous Delivery}
\acrodef{cncf}[CNCF]{Cloud Native Computing Foundation}
\acrodef{cni}[CNI]{Container Network Interface}
\acrodef{cnn}[CNN]{Convolutional Neural Network}
\acrodef{cpe}[CPE]{Customer Premise Equipment}
\acrodef{crd}[CRD]{Custom\-Resource\-Definition}
\acrodef{cri}[CRI]{Container Runtime Interface}
\acrodef{csi}[CSI]{Container Storage Interface}
\acrodef{ddos}[DDoS]{Distributed Denial of Service}
\acrodef{dl}[DL]{Deep Learning}
\acrodef{dlp}[DLP]{Data Loss/Leakage Prevention}
\acrodef{dnn}[DNN]{Deep Neural Network}
\acrodef{dns}[DNS]{Domain Name System}
\acrodef{dos}[DoS]{Denial of Service}
\acrodef{dpdk}[DPDK]{Data Plane Development Kit}
\acrodef{dpi}[DPI]{Deep Packet Inspection}
\acrodef{ebpf}[eBPF]{extended Berkeley Packet Filter}
\acrodef{eks}[EKS]{Amazon Elastic Kubernetes Service}
\acrodef{ewma}[EWMA]{Exponential Weighted Moving Average}
\acrodef{faas}[FaaS]{Function as a Service}
\acrodef{fl}[FL]{Federated Learning}
\acrodef{fnr}[FNR]{False Negative Rate}
\acrodef{foss}[FOSS]{Free and Open-Source Software}
\acrodef{fpr}[FPR]{False Positive Rate}
\acrodef{fpu}[FPU]{Floating Point Unit}
\acrodef{fvg}[\textsc{FedAvg}]{Federated Averaging}
\acrodef{gc}[GC]{Garbage Collector}
\acrodef{gcp}[GCP]{Google Cloud Platform}
\acrodef{gdpr}[GDPR]{General Data Protection Regulation}
\acrodef{gke}[GKE]{Google Kubernetes Engine}
\acrodef{gpu}[GPU]{Graphics Processing Unit}
\acrodef{hpa}[HPA]{Horizontal Pod Autoscaler}
\acrodef{grpc}[gRPC]{gRPC Remote Procedure Call}
\acrodef{gro}[GRO]{Generic Receive Offload}
\acrodef{gso}[GSO]{Generic Segmentation Offload}
\acrodef{ha}[HA]{Hardware Appliance}
\acrodef{iaas}[IaaS]{Infrastructure as a Service}
\acrodef{ics}[ICS]{Industrial Control System}
\acrodef{ids}[IDS]{Intrusion Detection System}
\acrodef{iid}[i.i.d.]{independent and identically distributed}
\acrodef{ilp}[ILP]{Integer Linear Programming}
\acrodef{iot}[IoT]{Internet of Things}
\acrodef{ips}[IPS]{Intrusion Prevention System}
\acrodef{isp}[ISP]{Internet Service Provider}
\acrodef{jit}[JIT]{Just-In-Time}
\acrodef{jsd}[JSD]{Jensen-Shannon Distance}
\acrodef{k8s}[K8s]{Kubernetes}
\acrodef{kep}[KEP]{Kubernetes Enhancement Proposals}
\acrodef{ldap}[LDAP]{Lightweight Directory Access Protocol}
\acrodef{llm}[LLM]{Large Language Model}
\acrodef{lru}[LRU]{Least Recently Used}
\acrodef{lstm}[LSTM]{Long Short-Term Memory}
\acrodef{mau}[MAU]{Match-Action Unit}
\acrodef{mbgd}[MBGD]{Mini-Batch Gradient Descent}
\acrodef{mips}[MIPS]{Millions of Instructions Per Second}
\acrodef{ml}[ML]{Machine Learning}
\acrodef{mlp}[MLP]{Multi-Layer Perceptron}
\acrodef{mssql}[MSSQL]{Microsoft SQL}
\acrodef{nat}[NAT]{Network Address Translation}
\acrodef{netbios}[NetBIOS]{Network Basic Input/Output System}
\acrodef{nf}[NF]{Network Function}
\acrodef{nfv}[NFV]{Network Function Virtualization}
\acrodef{nic}[NIC]{Network Interface Controller}
\acrodef{nids}[NIDS]{Network Intrusion Detection System}
\acrodef{nn}[NN]{Neural Network}
\acrodef{nsc}[NSC]{Network Service Chaining}
\acrodef{ntp}[NTP]{Network Time Protocol}
\acrodef{of}[OF]{OpenFlow}
\acrodef{ood}[o.o.d.]{out-of-distribution}
\acrodef{oom}[OOM]{Out-of-Memory}
\acrodef{os}[OS]{Operating System}
\acrodef{ovs}[OVS]{Open vSwitch}
\acrodef{p4}[P4]{Programming Protocol-independent Packet Processors}
\acrodef{pca}[PCA]{Principal Component Analysis}
\acrodef{pess}[PESS]{Progressive Embedding of Security Services}
\acrodef{pid}[PID]{Process Identifier}
\acrodef{pisa}[PISA]{Protocol Independent Switch Architecture}
\acrodef{pop}[PoP]{Point of Presence}
\acrodef{portmap}[Portmap]{Port Mapper}
\acrodef{ppv}[PPV]{Positive Predictive Value}
\acrodef{ps}[PS]{Port Scanner}
\acrodef{pss}[PSS]{Pod Security Standard}
\acrodef{qoe}[QoE]{Quality of Experience}
\acrodef{qos}[QoS]{Quality of Service}
\acrodef{rbac}[RBAC]{Role-Based Access Control}
\acrodef{rnn}[RNN]{Recurrent Neural Network}
\acrodef{rtt}[RTT]{Round-Trip Time}
\acrodef{rpc}[RPC]{Remote Procedure Call}
\acrodef{sa}[SA]{Service Account}
\acrodef{sdn}[SDN]{Software Defined Networking}
\acrodef{sfnr}[sFNR]{system False Negative Rate}
\acrodef{sig}[SIG]{Special Interest Group}
\acrodef{sla}[SLA]{Service Level Agreement}
\acrodef{snf}[SNF]{Security Network Function}
\acrodef{snmp}[SNMP]{Simple Network Management Protocol}
\acrodef{ssdp}[SSDP]{Simple Service Discovery Protocol}
\acrodef{svm}[SVM]{Support Vector Machine}
\acrodef{tc}[TC]{Traffic Control}
\acrodef{tftp}[TFTP]{Trivial File Transfer Protocol}
\acrodef{tor}[ToR]{Top of Rack}
\acrodef{tpr}[TPR]{True Positive Rate}
\acrodef{tsp}[TSP]{Telecommunication Service Provider}
\acrodef{ttl}[TTL]{Time to Live}
\acrodef{udp}[UDP]{User Datagram Protocol}
\acrodef{vm}[VM]{Virtual Machine}
\acrodef{vne}[VNE]{Virtual Network Embedding}
\acrodef{vnep}[VNEP]{Virtual Network Embedding Problem}
\acrodef{vnf}[VNF]{Virtual Network Function}
\acrodef{vpn}[VPN]{Virtual Private Network}
\acrodef{vsnf}[VSNF]{Virtual Security Network Function}
\acrodef{waf}[WAF]{Web Application Firewall}
\acrodef{wan}[WAN]{Wide Area Network}
\acrodef{xdp}[XDP]{eXpress Data Path}
\acrodefplural{pss}[PSSs]{Pod Security Standards}

\title[Let the Signal Set the Pace: Workload-Agnostic Adaptive Sampling]{Let the Signal Set the Pace: Workload-Agnostic\texorpdfstring{\\}{ }Adaptive Sampling}

\author{Matteo Franzil}
\email{matteo.franzil@unitn.it}
\orcid{0009-0001-1273-3936}
\affiliation{%
  \institution{University of Trento and Fondazione Bruno Kessler}
  \city{Trento}
  \country{Italy}
}

\author{Luis Augusto Dias Knob}
\email{l.diasknob@fbk.eu}
\orcid{0000-0001-7291-7780}
\affiliation{%
  \institution{Fondazione Bruno Kessler}
  \city{Trento}
  \country{Italy}
}

\author{Domenico Siracusa}
\email{domenico.siracusa@unitn.it}
\orcid{0000-0002-5640-6507}
\affiliation{%
  \institution{University of Trento}
  \city{Trento}
  \country{Italy}
}

\renewcommand{\shortauthors}{Franzil et al.}

\begin{abstract}
Sampling can preserve the overall trend of a monitored signal while missing the
very events it is meant to capture. Periodic sampling cannot react when metrics
alternate between stable and bursty periods, so short excursions and large values may fall entirely between samples. This motivates adaptive sampling:
however, existing approaches often assume a particular signal structure or rely
on workload-specific information or prediction models. To remove this dependency, we
present \ourtool, an adaptive sampling algorithm that concentrates observations
around changes in the signal, using only the observations it has already sampled
and with no offline bootstrapping or workload-specific tuning. \ourtool uses a
lightweight statistical tracker updated at runtime: as new samples arrive, an
urgency controller dynamically adjusts the sampling interval, shortening it
after changes and lengthening it during stable periods. We evaluate this design
against periodic sampling and literature-inspired adaptive baselines using cloud
workload traces, Java allocation monitoring, I/O monitoring, and Kubernetes
autoscaling. Over the CloudPerfTrace traces, no tested adaptive configuration
both samples less and retains more peaks than \ourtool's default configuration.
At matched sample counts, \ourtool collects up to $3\times$ as many peaks as
periodic sampling.
\end{abstract}

\maketitle

\makeatletter
\fancypagestyle{standardpagestyle}{%
  \fancyhf{}%
  \renewcommand{\headrulewidth}{\z@}%
  \renewcommand{\footrulewidth}{\z@}%
  \fancyhead[LE,LO]{\ACM@linecountL}%
  \fancyhead[RE,RO]{\ACM@linecountR}%
  \fancyfoot[C]{\if@ACM@printfolios\footnotesize\thepage\fi}%
}
\pagestyle{standardpagestyle}
\makeatother

\section{Introduction}
\label{sec:intro}

Host-side observability has become fundamental for diagnosing performance
regressions, enforcing service-level objectives, and triaging production
failures~\cite{levinViperProbeRethinkingMicroservice2020,sekarEAuditFastScalable2024}.
The resulting measurements can trigger alerts, guide operational decisions, and
help identify
bottlenecks~\cite{caviglioneKernellevelTracingDetecting2021,shenNetworkCentricDistributedTracing2023}.
These uses depend on receiving enough information, and often on receiving it
soon after the monitored system changes.

On end hosts, these measurements usually take two forms: numerical
streams (e.g., syscall rates, queue depths, latency estimates) and discrete
events (e.g., audit logs, trace spans, error reports). The latter are commonly
processed asynchronously outside of the host generating
them~\cite{hassanScalableClusterAuditing2018,inamSoKHistoryVast2023}. In
contrast, numerical streams are often consumed by on-machine downstream
systems such as autoscalers and anomaly detectors, which depend on a timely and
statistically faithful view of the signal. However, as the rate of data
collection and processing increases, so do costs~\cite{cornacchiaObservabilityEatingYour2026,katsarosSelfadaptiveHierarchicalMonitoring2012},
using resources otherwise available for application processing.

A common way to address this issue is to sample at a fixed rate, low enough to
keep overhead manageable but high enough to capture the overall trend of the
signal~\cite{cornacchiaObservabilityEatingYour2026}. However, modern workloads
are highly dynamic and often exhibit non-stationary
behavior~\cite{chenAdaptiveManagementMicroservices2026}, and system metrics can
jump from near-zero to large values
quickly~\cite{ntlanguModellingNetworkTraffic2017}. Catching these bursts
matters: even a short-lived excursion can represent a threshold violation, break
an SLO, or expose a transient system
bottleneck~\cite{brumProvidingFinegrainedNetwork2023,
huangEfficientStrategyOnline2019,cornacchiaObservabilityEatingYour2026}.
If a burst falls entirely between two samples, it cannot be guaranteed to be
observed, but once a change persists long enough, failing to
react to it may still mean failing the monitoring task.

As a result, choosing a fixed sampling rate is difficult. A rate that works for
one workload may waste samples on another, and the same workload may change or
be reconfigured, invalidating the original choice. To address this, the
research community has proposed adaptive sampling techniques that adjust the
sampling rate at runtime. To do so, however, the sampler needs some evidence
about when the sampling rate should change. Prior work derives this evidence
from signal sparsity~\cite{huangEfficientStrategyOnline2019}, workload
characteristics, or runtime
behavior~\cite{mertzSoftwareRuntimeMonitoring2023,magalhaesAdaptiveProfilingRootCause2011}.
These cues can be effective when their assumptions hold, but are harder to
transfer unchanged to different workloads or metrics. Adaptation can also rely
on prediction models~\cite{liuAdaptiveCloudMonitoring2020}, but these models may
become stale as workload behavior changes, a form of concept
drift~\cite{bifetLearningTimeChangingData2007}.

The gap is therefore not whether sampling can adapt, but whether it can do so
without a workload model or an external trigger. We ask: \emph{how far can an
end-host monitor adapt its sampling interval using only the dynamics of the
stream it is observing?} To explore this, we propose \textit{\ourtool}. \ourtool adapts the sampling interval at runtime using only the observed stream. An exponentially weighted tracker summarizes recent behavior, while an urgency controller combines several indicators of variability into a normalized score, shortening or lengthening the sampling interval accordingly.

\ourtool builds on the observation that recent behavior of a monitored metric can guide how soon it should be sampled again. Stable observations allow the sampler to back off, while sustained changes provide evidence that denser sampling could be useful. This does not require knowing which workload produced the metric or what shape it is expected to have. The controller only uses values it has already sampled, so the same configuration applies across workloads and metrics without per-application tuning or offline bootstrapping.

This design is most useful when changes persist long enough to become observable and shared monitoring infrastructure must serve different workloads. This setting is common in shared monitoring deployments spanning many services or hosts,
where maintaining separate policies for each workload would require repeated profiling and configuration.
Consider cluster-wide monitoring agents, e.g., node-level collectors deployed as \ac{k8s} DaemonSets. On each node, the same collector may observe different applications and containers over time as they are scheduled, scaled, or replaced. Requiring a workload-specific sampling policy in this setting would require per-application profiling and configuration for a component that is otherwise shared across the cluster. The same issue appears in generic \ac{ebpf} host monitors, where a single probe infrastructure may collect syscalls or resource metrics for unrelated applications sharing the same machine.

We evaluate \ourtool in multiple settings.
We first use the CloudPerfTrace
dataset~\cite{shahbaziniaCloudFormerAttentionBasedPerformance2026a} to test
whether the underlying algorithmic idea is effective across different signals,
comparing it with cost-matched periodic sampling and simple adaptive alternatives
inspired by prior work.
Across five traces, \ourtool uses the same default configuration
and no tested configuration of these adaptive baselines achieves both a lower
sampling rate and higher peak recall. At matched budgets, \ourtool
captures up to $3\times$ as many of the top $5\%$ values by magnitude as periodic
sampling.

We then ask what we give up by refusing workload-specific information. We apply
\ourtool unchanged to Java allocation monitoring and compare it against a policy
that explicitly adapts to runtime
behavior~\cite{mertzSoftwareRuntimeMonitoring2023}. Despite being applied to
previously unseen workloads without workload-specific tuning, \ourtool remains
competitive; which policy performs best ultimately depends on the workload. The
real-world experiments further show where this flexibility helps and where its
benefits fade away. On I/O syscall monitoring, \ourtool skips 65.4\% of
observations on a stable PostgreSQL workload while maintaining a correlation of
0.985, whereas on the more irregular Redis workload it increases its sampling
rate and monitors more densely. Finally, we ask whether adaptive sampling affects a system that consumes the
resulting measurements. In a live
\ac{k8s} autoscaling scenario, \ourtool reduces metric updates while preserving
overall application behavior.

\section{Background and related work}
\label{sec:soa}

End-host monitoring is a critical component of modern
systems~\cite{levinViperProbeRethinkingMicroservice2020}, and modern frameworks
such as \ac{ebpf} have further enabled efficient visibility into kernel- and
user-space
operations~\cite{sekarEAuditFastScalable2024,shenNetworkCentricDistributedTracing2023}.
However, this monitoring does not come for free: preventing resource contention
and service interference is a challenge well recognized in the
literature~\cite{gebaiSurveyAnalysisKernel2019,liuUnderstandingPerformanceEBPF2024,miolaMeasuringCostLinux2024,shahinfarDemystifyingPerformanceEBPF2025}.

\paragraph{Static sampling.}

To mitigate this cost, a common approach is to sample the observed signal at a
fixed rate. The Nyquist--Shannon sampling
theorem~\cite{shannonCommunicationPresenceNoise1949}, however, establishes that
a band-limited signal can be reconstructed from uniform samples taken at more
than twice its highest frequency. In end-host monitoring, the
issue arises even earlier: software traces and system metrics rarely have known,
stable bandwidths. Instead, they exhibit irregular bursts and changing
regimes~\cite{ntlanguModellingNetworkTraffic2017}, which are hard to model and
predict. Thus, fixed-rate samplers must trade overhead against information
loss: sampling more frequently preserves detail at higher cost, while sampling
less risks losing information~\cite{amadoPeregrineMLbasedMalicious2024}.

\paragraph{Adaptive sampling.}

To address the limitations of static sampling, adaptive monitoring approaches
have been proposed to improve reactivity to workload changes.
One approach is to observe the full stream and reduce only what is emitted.
For example, Daoud et al.~\cite{daoudDynamicTracebasedSampling2017}
continuously observe all memory allocation/release events and emit a
memory-usage sample when either a periodic timer expires or the accumulated
memory variation exceeds a threshold. This reduces the amount of data emitted,
but the monitor still has to inspect every underlying event.

Reducing collection itself requires a different decision:
the sampler must decide when to take the next observation.
Existing approaches make this decision using other information available to the
system. For example, Katsaros et
al.~\cite{katsarosSelfadaptiveHierarchicalMonitoring2012} propose a
self-adaptive mechanism that adjusts monitoring intervals on-the-fly based on
Quality of Service (QoS) demands. Similarly, Mertz and
Nunes~\cite{mertzSoftwareRuntimeMonitoring2023} tune an adaptive sampler to
reduce the overhead of runtime monitoring in response to workload changes. In
the networking domain, Brum et al.~\cite{brumProvidingFinegrainedNetwork2023}
adjust telemetry collection in response to specific network routing events.
Other methods use properties of the monitored signal or its relation to workload
behavior. For example, Huang et al.~\cite{huangEfficientStrategyOnline2019}
divide the signal into fixed-size windows and adapt the sampling rate based on
the observed sparsity of each window. Magalhaes and
Silva~\cite{magalhaesAdaptiveProfilingRootCause2011} measure the correlation
between workload and transaction response time, sampling more when this
correlation deteriorates.

These methods work well when the information they rely on is available and
relevant. However, the same assumptions may not hold for a different metric or
workload: sparsity-based methods rely on a particular window structure,
correlation-based methods need quality data synchronized with the stream, and
event-driven methods require triggers tailored for the system. If the metric,
workload, or available context changes, these cues may disappear or stop being
useful.

\section{\ourtoolname}
\label{sec:adaptive-tracking}

We target high-frequency numerical signals consumed by on-machine (or
near-machine) pipelines such as load balancers, anomaly detectors, and
autoscalers. These data are
derived from directly sampled metrics (e.g., CPU utilization, open file
descriptors) and from high-frequency event streams (e.g., system call counts
over a fixed interval). While some of these metrics are natively exposed as
monotonic counters, we assume rates can be trivially derived from successive counter deltas and elapsed time.

Accordingly, we model the metrics we monitor as a univariate discrete-time
stream $\{x_t\}_{t=1}^T$, where $x_t \in \mathbb{R}$. We formalize the problem
as follows: given a stream and interval bounds $I_{\min}$ and $I_{\max}$, can
we design a lightweight real-time controller that adaptively
selects a sequence of sampling intervals $\{I_t\}_{t=1}^T$ such that the
following objectives are satisfied:

\begin{itemize}
    \item \textbf{R1: model-free operation.} It must operate without \emph{a priori}
    knowledge of the signal's frequency content, bandwidth, or distribution,
    using only sampled values from the monitored stream;
    \item \textbf{R2: fast online reaction.} After observing a change,
    it must adjust its sampling interval within a limited number of samples;
    \item \textbf{R3: bounded monitoring interval.} It must provide an upper
    bound on the time between observations, limiting how long the monitor can
    remain blind to a new event;
    \item \textbf{R4: bounded processing and state.} Its per-sample processing and state must remain bounded independently of stream length, avoiding data structures that grow with the input.
\end{itemize}

\subsection{Architecture overview}
\label{subsec:architecture}

\begin{figure}[t]
\centering
\resizebox{\columnwidth}{!}{%

\begin{tikzpicture}[
    node distance=1.5cm and 2.2cm,
    font=\normalsize,
    coreblock/.style={
        rectangle,
        draw=blue!60!black,
        fill=blue!5,
        line width=0.9pt,
        rounded corners=4pt,
        align=center,
        inner sep=6pt,
        minimum width=4.75cm,
        minimum height=1.7cm,
    },
    extblock/.style={
        rectangle,
        draw=teal!60!black,
        fill=teal!5,
        line width=0.9pt,
        rounded corners=4pt,
        align=center,
        inner sep=6pt,
        minimum width=4.7cm
    },
    container/.style={
        rectangle,
        draw=gray!50,
        fill=gray!4, %
        dashed,
        line width=1.2pt,
        rounded corners=6pt,
        inner sep=18pt
    },
    containerlabel/.style={
        font=\bfseries\color{gray!80!black},
        anchor=north west,
        inner sep=6pt
    },
    arrow/.style={
        -{Stealth[scale=1.2]},
        draw=gray!30!black,
        line width=1pt
    },
    labelstyle/.style={
        font=\normalsize\itshape,
        color=black!80
    }
]

    \node (execution) [coreblock] {
        \textbf{Execution controller} \\
        \normalsize Implements sampling \\
        \normalsize based on $I_t$, $c_t$
    };

    \node (tracker) [coreblock, right=of execution] {
        \textbf{Tracker (\S 3.1)} \\
        \normalsize Computes running $\mu_t$ \& $v_t$ \\
        \normalsize Performs outlier Z-test ($z_t$)
    };

    \node (urgency) [coreblock, below=of tracker] {
        \textbf{Urgency controller (\S 3.2)} \\
        \normalsize Computes urgency $u_t$
    };

    \node (mapping) [coreblock, left=of urgency] {
        \textbf{Interval mapping (\S 3.3)} \\
        \normalsize Maps urgency $u_t$ \\ \normalsize to next sample interval $I_t$
    };

    \coordinate (topmid) at ($(execution.north)!0.5!(tracker.north)$);
    \coordinate (botmid) at ($(mapping.south)!0.5!(urgency.south)$);

    \node (source) [extblock, above=1.4cm of topmid] {
        \textbf{Event sources} \\
        \normalsize eBPF hooks / Tracepoints / \texttt{procfs} / $\ldots$
    };

    \node (consumers) [extblock, below=0.9cm of botmid] {
        \textbf{Downstream consumers} \\
        \normalsize Kubernetes HPA / Autoscalers / Anomaly Detectors
    };

    \begin{scope}[on background layer]
        \node (tool_bg) [container, fit=(execution) (tracker) (urgency) (mapping)] {};
        \node at (tool_bg.north west) [containerlabel] {\MakeUppercase{\ourtoolname}};
    \end{scope}

    \draw [arrow] (source.south) -- ++(0,-0.4) -| (execution.north)
        node[pos=0.25, above, labelstyle] {Raw data stream};

    \draw [arrow] (execution.east) -- (tracker.west)
        node[midway, above, font=\normalsize\bfseries, color=blue!60!black] {If sampled}
        node[midway, below, labelstyle] {(if $c_t \ge I_t$)};

    \draw [arrow] (tracker.south) -- (urgency.north)
        node[midway, right, labelstyle] {Tracker state};

    \draw [arrow] (urgency.west) -- (mapping.east)
        node[midway, above, labelstyle] {Urgency ($u_t$)};

    \draw [arrow] (mapping.north) -- (execution.south)
        node[midway, left, labelstyle] {Next interval ($I_t$)};

    \draw [arrow] (execution.west) -- ++(-0.8,0) |- (consumers.west)
        node[pos=1.24, above left, xshift=-1.55cm, labelstyle, align=right] {Sampled stream};

\end{tikzpicture}
}%
\caption{\ourtool's architecture from a control perspective.
$I_t$ is the sampling interval, $c_t$ is the elapsed-step counter, and $u_t$ is the urgency score.}
\label{fig:architecture}
\Description{\ourtool's architecture. On top, a block called "Event sources" signals how data are collected from the system. These data are sent to the "Execution Controller" block, which implements sampling based on the current interval and elapsed-step counter. If a sample is taken, it is sent to the "Exponentially weighted tracker" block, which computes running mean and variance and performs an outlier Z-test. The tracker state is then sent to the "Urgency controller" block, which computes an urgency score. This score is then mapped to the next sample interval by the "Interval mapping" block, which sends it back to the execution controller. Finally, sampled data are sent to downstream consumers such as Kubernetes HPA, autoscalers, and anomaly detectors.}
\end{figure}
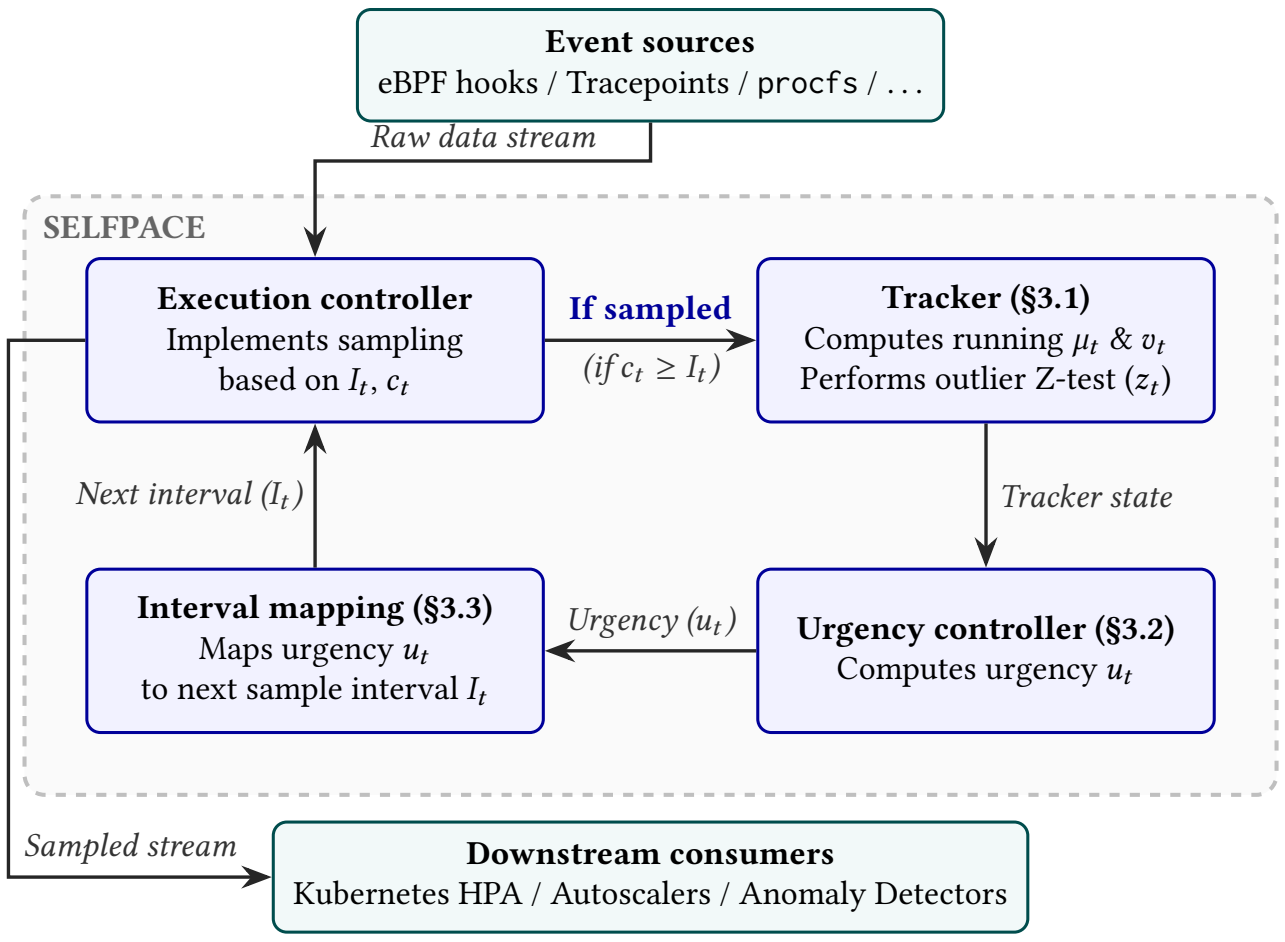

Figure~\ref{fig:architecture} shows the architecture of \ourtool.
\ourtool has two main components: an exponentially weighted tracker and an urgency controller that determines how many time steps should elapse before the next sample is collected.

Given a generic execution controller connected to a data source (e.g., \ac{ebpf}
code counting system calls), the tracker (Section~\ref{subsec:tracker-only})
receives a stream of observations $\{x_t\}_{t=1}^T$ and computes a set of
running statistics that summarize the recent characteristics of the signal. This
information is then sent to an urgency controller
(Section~\ref{subsec:urgency}), which computes a composite score that reflects
the current volatility of the signal. The urgency score is then mapped to a
sampling interval $I_t$ (Section~\ref{subsec:urgency-to-interval-theory}), which
determines when the next observation should be sampled. The execution controller
receives the new $I_t$, restarting the process. As a result, the tracker and
urgency-controller components continuously adapt to the signal dynamics. When points are
not sampled, the tracker state, urgency score, and sampled-status history remain
unchanged.

\begin{table}
\footnotesize
\renewcommand{\arraystretch}{1}
\begin{tabular}{@{}l p{0.32\textwidth} l@{}}

\hline
Symbol & Meaning & Default \\
\hline
\multicolumn{3}{@{}l}{\textbf{General and tracker}} \\
$x_t$ & signal at base step $t$ & -- \\
$T$ & stream length in base steps & -- \\
$S$ & number of sampled observations & -- \\
$c_t$ & steps since last sample & -- \\
$u_t$ & urgency score in $[0,1]$ & -- \\
$I_t$ & sampling interval & -- \\
$I_{\min}$ & minimum interval & $1$ \\
$I_{\max}$ & maximum interval & $20$ \\
$\mathcal{T}_t$ & tracker statistics $(\mu_t,v_t)$ & -- \\
$\mu_t$ & running mean & -- \\
$v_t$ & running variance & -- \\
$z_t$ & standardized deviation & -- \\
$\alpha_t$ & effective learning rate & -- \\
$\alpha_0$ & base learning rate & $0.05$ \\
$\beta$ & learning-rate damping & $0.5$ \\
$\tau_z$ & outlier threshold & $1.0$ \\
$K$ & consecutive-outlier drift tolerance & $3$ \\
\hline
\multicolumn{3}{@{}l}{\textbf{Urgency}} \\
$\sigma_{\mathrm{ref}}$ & reference standard deviation & $0$ (auto) \\
$W$ & Normal observations for warm-up & $5$ \\
$\eta$ & reference adaptation rate & $0.01$ \\
$\mathcal{H}_t$ & recent sampled-status history & -- \\
$\mathcal{A}$ & eventful statuses: \textsc{Outlier}, \textsc{DriftReset} & -- \\
$s_t$ & sampled tracker status & -- \\
$M$ & instability window length & $20$ \\
$q_t^{(v)}$ & variance component & -- \\
$q_t^{(i)}$ & instability component & -- \\
$q_t^{(d)}$ & drift component & -- \\
$q_t^{(o)}$ & outlier component & -- \\
$\lambda_d$ & drift decay & $0.90$ \\
$\lambda_o$ & outlier decay & $0.85$ \\
$r_t$ & raw urgency & -- \\
$\lambda_c$ & cooldown rate & $0.10$ \\
$\lambda_u$ & urgency smoothing & $0.6$ \\
$\tau_u$ & cooldown threshold & $0.2$ \\
\hline
\end{tabular}
\caption{Notation and default parameter values.}
\label{tab:notation}
\vspace{-1.2em}
\end{table}

\subsection{Exponentially weighted tracker}
\label{subsec:tracker-only}

\begin{algorithm}[t]
\small
\caption{UpdateTracker}
\label{alg:tracker}
\LinesNumbered
\KwIn{observation $x_t$, tracker state $\mathcal{T}_{t-1}=(\mu_{t-1},v_{t-1})$}
\If{tracker uninitialized}{
    initialize $\mu_t$ and $v_t$ (Eq. \ref{eq:tracker-initialization}, \ref{eq:tracker-initialization-variance})\;
    \Return $\mathcal{T}_t$, \textsc{Init}, $0$\;
}
compute $z_t$ (Eq. \ref{eq:tracker-z-score})\;
\eIf{$|z_t| > \tau_z$}{
    \eIf{K consecutive outliers}{
        reinitialize $\mu_t$ and $v_t$ (Eq. \ref{eq:tracker-drift-reset}, \ref{eq:tracker-drift-reset-variance})\;
        \Return $\mathcal{T}_t$, \textsc{DriftReset}, $z_t$\;
    }{
        $\mu_t \gets \mu_{t-1}$, $v_t \gets v_{t-1}$\;
        \Return $\mathcal{T}_t$, \textsc{Outlier}, $z_t$\;
    }
}{
    update $\alpha_t$ based on $z_t$ (Eq. \ref{eq:learning-rate-modulation})\;
    update $\mu_t$ and $v_t$ using $\alpha_t$ (Eq. \ref{eq:tracker-update}, \ref{eq:tracker-update-variance})\;
    \Return $\mathcal{T}_t$, \textsc{Normal}, $z_t$\;
}
\end{algorithm}

The tracker is the core component of the algorithm. It maintains a
local baseline for the sampling decision, represented by a running mean $\mu_t$
and variance $v_t$. Algorithm~\ref{alg:tracker} summarizes the tracker update
procedure, which is invoked whenever a new observation is sampled. Detailed
notation and default parameter values are provided in Table~\ref{tab:notation}.

\paragraph{Initialization.}

Given an observation $x_t \in \mathbb{R}$ at time $t$, the tracker checks
whether it has been initialized. If not, it uses $x_t$ to set the initial
state:

\begin{align}
\label{eq:tracker-initialization} \mu_1 &= x_1, \\
\label{eq:tracker-initialization-variance} v_1 &= (0.1 \cdot |x_1|)^2,
\end{align}

where $v_1$ is initially set to a small value that scales with the magnitude of the
first observation.

\paragraph{Outlier test.}
Given the previous state $(\mu_{t-1},v_{t-1})$, the incoming point
is scored by a normalized deviation:
\begin{equation}
\label{eq:tracker-z-score} z_t = \frac{x_t - \mu_{t-1}}{\sqrt{v_{t-1}} + \varepsilon},
\qquad \varepsilon > 0.
\end{equation}

If $|z_t| > \tau_z$, the point is treated as an outlier and is not
incorporated into the baseline (i.e., the previous mean and variance are retained). The tracker maintains a counter of consecutive outlier points:
if the current point is an outlier, the counter is incremented; otherwise, it is reset to zero. If the counter reaches $K$ consecutive
outlier points, the tracker triggers a drift reset, clears the counter, and hard-resets:
\begin{align}
\label{eq:tracker-drift-reset} \mu_t &= x_t, \\
\label{eq:tracker-drift-reset-variance} v_t &= (0.1 \cdot |x_t|)^2.
\end{align}

\paragraph{Normal update.}
If the point is not an outlier, the tracker modulates the effective learning rate
$\alpha_t$, i.e., the weight given to the new observation, based on the
magnitude of $z_t$. Specifically,

\begin{equation} \label{eq:learning-rate-modulation}
    \alpha_t = \alpha_0 \left(1 - \beta \frac{\exp\!\left(-\frac{z_t^2}{2}\right) }{\sqrt{2\pi}} \right),
\end{equation}

where $\beta$ is the learning-rate damping. Since the Gaussian density peaks at
$1/\sqrt{2\pi}$, the maximum attenuation is
$\beta/\sqrt{2\pi}$ of the base learning rate $\alpha_0$. This modulation
allows the tracker to adapt more quickly to points that are farther from the
current baseline, while being more conservative for points that are close to it.

The mean and variance are then updated as
\begin{align}
\label{eq:tracker-update} \mu_t &= (1-\alpha_t)\mu_{t-1} + \alpha_t x_t, \\
\label{eq:tracker-update-variance} v_t &= (1-\alpha_t)v_{t-1} + \alpha_t (x_t - \mu_{t-1})^2.
\end{align}
Intuitively, points close to the current baseline induce smaller updates, which
stabilize the tracker; points farther away but still
accepted increase the correction, allowing the tracker to follow slower regime
changes without forcing a reset.

Finally, the tracker defines a status $s_t$ that indicates whether:
\begin{itemize}
    \item the tracker was uninitialized and the point was used to initialize it (\textsc{Init});
    \item the point was accepted and used to update the baseline (\textsc{Normal});
    \item the point was an outlier and was rejected (\textsc{Outlier});
    \item the point was an outlier and triggered a drift reset (\textsc{DriftReset}).
\end{itemize}

This status is returned along with the updated tracker state and the score $z_t$
to the controller, which uses it to update the list of recent sampled statuses $\mathcal{H}_t$, and the urgency score $u_t$ as described in the next section.

\subsection{Urgency and its components}
\label{subsec:urgency}

The outcome of the tracker is used to compute an urgency score that reflects the
current volatility of the signal. To do so, the urgency controller maintains
four components that summarize different aspects of the signal dynamics:
variance, instability, drift, and outliers. Each component is updated whenever a
new observation is sampled, and the urgency score is computed as the maximum of
these components, normalized to lie in $[0,1]$.

We define an urgency score $u_t \in [0,1]$, where $u_t=1$ means
\emph{sample as fast as possible} and $u_t=0$ means
\emph{sample as slowly as allowed}.

\paragraph{Initialization.}
The urgency is initialized to its maximum value ($u_0 = 1$) so that the system starts in a highly attentive state. The drift and outlier components are initialized to zero ($q_0^{(d)} = 0$, $q_0^{(o)} = 0$).

\paragraph{Warm-up and variance reference.}
To normalize variability, the method uses a reference standard deviation
$\sigma_{\mathrm{ref}}$. If this quantity is not specified a priori,
the algorithm samples at the minimum interval during a warm-up phase until it has
observed $W$ sampled points with status \textsc{Normal}, at which point it
initializes the reference to
\begin{equation}
\sigma_{\mathrm{ref}} = \sqrt{v_t}
\end{equation}
from the tracker state at the end of the warm-up. During this phase,
$u_t=1$, ensuring the signal is sampled at the maximum permitted rate. To avoid
biasing the reference with outliers, the warm-up requires $W$ \textsc{Normal}
observations, skipping any points that are \textsc{Outlier} or
\textsc{DriftReset}. After the warm-up,
$\sigma_{\mathrm{ref}}$ is adapted online by exponential blending:
\begin{equation}
\sigma_{\mathrm{ref}} = (1-\eta)\sigma_{\mathrm{ref}} + \eta \sqrt{v_t},
\end{equation}
with a small adaptation rate $\eta$.

\paragraph{Variance component.}
The first component, $q_t^{(v)}$, measures whether the current variability exceeds the reference regime:
\begin{equation}
q_t^{(v)}
=
\operatorname{clip}_{[0,1]}\!\left(
    \frac{\sqrt{v_t}}{\sigma_{\mathrm{ref}}+\varepsilon} - 1
\right),
\end{equation}
where $\operatorname{clip}_{[0,1]}$ is an operator that restricts values to $[0,1]$.
This component is therefore zero when the current variability is at or below the
reference level, and approaches one as the variability grows beyond that level.

\paragraph{Instability component.}
The second component, $q_t^{(i)}$, measures the fraction of recent sampled
points that were outliers or drift resets.

Let $\mathcal{A}=\{\textsc{Outlier},\textsc{DriftReset}\}$ be
the set of ``eventful'' statuses, and $\mathcal{H}_t=(h_{t,1},\ldots,h_{t,m})$
the history of the most recent $m\leq M$ sampled statuses. The instability component is zero for an empty history; otherwise, it is computed as the fraction of eventful statuses:

\begin{equation}
q_t^{(i)}
=
    \frac{1}{m}\sum_{i=1}^{m} \mathbf{1}\!\left[h_{t,i} \in \mathcal{A}\right]
.
\end{equation}

\paragraph{Drift component.}
The third component, $q_t^{(d)}$, reacts to drift events (detected by the tracker after $K$ consecutive outliers are observed).

Every time $s_t =$ \textsc{DriftReset}, $q_t^{(d)}$ is immediately set to $1$.
After that, $q_t^{(d)}$ decays exponentially on subsequent sampled updates
until the next drift reset:

\begin{equation}
q_t^{(d)} =
\begin{cases}
1, & s_t = \textsc{DriftReset},\\
\operatorname{clip}_{[0,1]}\!\left(\lambda_d q_{t-1}^{(d)}\right), & \text{otherwise},
\end{cases}
\end{equation}
where $\lambda_d \in (0,1)$ is a decay factor.

\paragraph{Outlier component.}
\label{subsec:outlier-component}

Finally, the fourth component $q_t^{(o)}$ reacts to \textit{individual} outlier points, detected by the tracker when $|z_t| > \tau_z$. Every time a point
is an outlier, a term $k_t$ is computed that measures how far the point lies beyond the threshold $\tau_z$:

\begin{equation}
k_t = \operatorname{clip}_{[0,1]}\!\left(\frac{|z_t|-\tau_z}{\tau_z}\right).
\end{equation}

Thus $k_t=0$ whenever the point is not an outlier, and approaches
1 for sufficiently large deviations. From this, the outlier component is updated as follows:

\begin{equation}
q_t^{(o)} =
\begin{cases}
\max\!\left(q_{t-1}^{(o)}, k_t\right), & s_t \in \mathcal{A},\\
\lambda_o q_{t-1}^{(o)}, & \text{otherwise},
\end{cases}
\end{equation}
with $\lambda_o \in (0,1)$. Unlike the drift component, which is set to 1 on a
drift reset, the outlier component is set to $k_t$ only if it is larger than the
previous value, so that urgency reflects the largest recent outlier deviation. On non-eventful sampled updates, it decays exponentially until the
next outlier or drift reset.

\paragraph{Aggregation and smoothing.}
The raw urgency is taken as the dominant component:
\begin{equation}
r_t = \max\!\left\{q_t^{(v)},\, q_t^{(i)},\, q_t^{(d)},\, q_t^{(o)}\right\}.
\end{equation}
The raw urgency is first smoothed by exponential blending ($\widetilde{u}_t = \lambda_u u_{t-1} + (1-\lambda_u) r_t$). Then, depending on a cooldown threshold $\tau_u$, the urgency is optionally cooled down to encourage faster decay:
\begin{equation}
u_t =
\begin{cases}
(1-\lambda_c)\widetilde{u}_t\, & r_t < \tau_u,\\
\widetilde{u}_t\, & \text{otherwise}.
\end{cases}
\end{equation}

As a result, abrupt spikes in the components drive the urgency upward, while the
cooldown mechanism allows it to decay faster at lower levels, preventing the
system from unnecessarily lingering in a high-attention state.

\paragraph{Discussion.}

The four components of the urgency score are designed to capture different
aspects of the signal dynamics. Variance provides a measure of variability, but
since the tracker leaves its statistics unchanged when it rejects an outlier, it
is insensitive to the presence of more extreme points that are being ignored. The
outlier and instability components address this limitation, by providing a
mechanism to raise the urgency if outliers are large or occur repeatedly.  The
drift component raises urgency when consecutive outliers trigger a reset,
keeping it elevated while the tracker settles into the new regime. Finally,
taking the maximum allows any of these components to ``step up'' when necessary,
and the various decay mechanisms ensure that the system can return to a
low-attention state in the absence of further events.

\subsection{Urgency-to-interval mapping}
\label{subsec:urgency-to-interval-theory}

Let $I_{\min},I_{\max} \in \mathbb{Z}$ with $1 \le I_{\min} \le I_{\max}$ denote
the minimum and maximum admissible sampling intervals. To obtain the current
interval $I_t$ used at time $t$ from the previously available urgency score
$u_{t-1}$, we apply a shaping function that maps the unit interval $[0,1]$ to
the integer interval $[I_{\min}, I_{\max}] \cap \mathbb{Z}$.
A straightforward choice is linear interpolation:

\begin{equation}
\widetilde{I}_t
=
I_{\max} - (I_{\max}-I_{\min})u_{t-1}.
\end{equation}

The final integer interval is then obtained by nearest-integer projection and clipping:
\begin{equation}
I_t = \min\!\left\{I_{\max},\max\!\left\{I_{\min},\operatorname{round}(\widetilde{I}_t)\right\}\right\}.
\end{equation}

Thus, $u_{t-1}=1$ gives $I_t=I_{\min}$ and $u_{t-1}=0$ gives
$I_t=I_{\max}$. In other words, \ourtool may adaptively sample
within the interval budget, but it cannot sample faster than $I_{\min}$ or back
off beyond $I_{\max}$. The clamp enforces \textbf{R3}. Section~\ref{sec:evaluation}
compares this linear mapping with alternative shaping rules.

Note that although $I_t$ is defined as an integer, it is agnostic to wall-clock
time and has no measurement unit. Thus, the actual sampling frequency is
determined by the base step $t$, which is system-dependent. For example, with a
1~ms base step, $I_t=5$ corresponds to a 5~ms sampling interval.

\subsection{Time and space complexity}
\label{subsec:complexity}

We now characterize the processing required by the controller. Let $S\leq T$
denote the number of sampled observations over $T$ base steps. We assume
fixed-precision arithmetic and constant-time scalar operations. The tracker update, drift counter,
variance reference, and interval mapping each require a fixed number of
operations. The same holds for all urgency components except instability,
which scans at most $M$ recent statuses.

The Python controller therefore requires $O(M)$ work per sampled update and $O(1)$ work at skipped steps, giving $O(T+S \cdot M)$ total
processing over the stream. It keeps $O(M)$ auxiliary state: the status history
containing at most $M$ entries, a warm-up counter, and a fixed number of scalars
and counters. The warm-up duration depends on how many observations receive
\textsc{Normal} status. For fixed $M$, processing per update is bounded
independently of $T$, total processing is $O(T)$, and auxiliary state is $O(1)$,
satisfying \textbf{R4}.

The history sum could instead be maintained by subtracting the outgoing
event indicator and adding the incoming one, avoiding the $M$-entry scan.
With a circular buffer, this would give $O(1)$ work per update and $O(M)$ history
storage. Scheduling only at selected observations would remove the per-base-step
gating work, giving $O(S \cdot M)$ total controller work with the history scan.

\subsection{Implementation}

All the algorithmic components described above are implemented in a single
Python module that is published open-source. The controller is
data-agnostic and can be applied to any univariate signal. To do so, we
provide runtime wrappers that interface with several data sources, including an
\ac{ebpf}-based probe for syscall monitoring, a \texttt{/proc}- and
\texttt{cgroup}-based collector for system metrics, and a synthetic trace
generator and ingestion pipeline for arbitrary signals.

\section{Evaluation}
\label{sec:evaluation}

We evaluate \ourtool in four stages, each asking a different question:

\begin{enumerate}
    \item Is the sampling strategy effective across different signals compared with periodic and simple adaptive alternatives?
    \item Without tuning, how does it fare against workload-aware adaptation?
    \item How does it react to different kinds of variability in live monitoring?
    \item How does adaptive sampling affect a downstream consumer?
\end{enumerate}

We study these questions on CloudPerfTrace traces
(Section~\ref{subsec:cloudperftrace}), Java allocation monitoring
(Section~\ref{subsec:dacapo}), I/O syscall monitoring (Section~\ref{sec:io}),
and Kubernetes autoscaling (Section~\ref{sec:k8s}). Before that, we describe the
common configuration and evaluation metrics and perform an ablation study on the
urgency-to-interval mapping.

\subsection{Experimental setup}

All experiments (including those in the following sections) were conducted on
bare-metal infrastructure, using servers equipped with AMD
EPYC 9224 processors (24 cores, 48 hardware threads), 384 GB of RAM, and Ubuntu 24.04
(kernel version 6.8.0).

As a data source for several evaluation experiments, we use
CloudPerfTrace~\cite{shahbaziniaCloudFormerAttentionBasedPerformance2026a}, a
collection of high-resolution performance traces from virtual machines. The
dataset contains a total of $206$ trace types over 11 different applications
(e.g., web search, object storage), with 1-second granularity\footnote{Full
dataset details available at
\url{https://huggingface.co/datasets/AmirShahbaz/CloudPerfTrace}}.

In all following experiments, we use the default configuration of \ourtool,
listed in Table~\ref{tab:notation} in Section~\ref{sec:adaptive-tracking}.  The
tracker and urgency parameters were selected during development using synthetic
and held-out CloudPerfTrace traces\footnote{None of the five traces evaluated in
Section~\ref{subsec:cloudperftrace} were used during this process.} and remain
fixed across experiments, with no per-trace tuning or optimization.  Throughout
this section, we additionally set $I_{\min}=1$ and $I_{\max}=20$, corresponding
to a maximum sampling interval of $20$ ticks.  Sections~\ref{sec:io}
and~\ref{sec:k8s} later adjust the interval bounds to reflect their different
timescales, but tracker and urgency parameters remain unchanged.

\subsection{Evaluation metrics}
\label{subsec:metrics}

We evaluate \ourtool using sampling cost, tracking
fidelity~\cite{mertzSoftwareRuntimeMonitoring2023}, and peak
recall~\cite{huangEfficientStrategyOnline2019}. All reported metrics are
retrospective and are computed after the full trace is available; reconstruction
may therefore use samples observed later in time.

\paragraph{Sample count and staleness.}
The \emph{sample ratio} $r=n_{\text{sampled}}/n_{\text{total}}$ measures the
fraction of points selected by the adaptive poller. We also track the maximum inter-sample gap $g_{\max}$, which
measures the longest interval between two consecutive samples.

\paragraph{Tracking quality.}

We evaluate tracker-state fidelity by comparing the running mean produced by the
fully sampled tracker ($\mu_t^{\mathrm{full}}$) with the adaptive tracker mean
reconstructed at every timestamp through linear interpolation
($\widetilde{\mu}_t^{\mathrm{adap}}$). We normalize their root mean square error
by the observed range of the original trace ($x_t$), yielding the
\textit{normalized root mean square error} of the mean (lower is better):

\begin{equation}
    \operatorname{NRMSE}_{\mu} = \frac{\sqrt{\frac{1}{T} \sum_{t=1}^{T} \left( \mu_t^{\mathrm{full}} - \widetilde{\mu}_t^{\mathrm{adap}} \right)^2}}{\max_t x_t-\min_t x_t}.
\end{equation}

\paragraph{Peak recall.}
To measure how well the adaptive tracker preserves short-lived, large-magnitude samples, we also
report the \emph{peak recall} $R_{5\%}$, which is the fraction of the top $5\%$
of raw values (by magnitude) that were sampled. This complements reconstruction
error by measuring whether large-magnitude observations, such as threshold violations
or short-lived excursions, are retained.

\paragraph{Pearson correlation.}

We also report the Pearson correlation coefficient $\rho$ between the fully
sampled and reconstructed tracker means. Higher values indicate stronger
positive correlation; $\rho=1$ denotes perfect positive correlation.

Throughout the result tables, $\downarrow$ means lower is better and
$\uparrow$ means higher is better for the indicated quantity.

\subsection{Urgency-to-interval mapping}
\label{subsec:urgency-interval}

Before comparing \ourtool with other samplers, we isolate one internal design
choice: the urgency-to-interval mapping introduced in
Section~\ref{sec:adaptive-tracking}. We compare the default linear mapping with
alternative shaping functions. Let $u$ be a generic urgency
value in $[0,1]$.  Before rounding and clipping as in
Section~\ref{subsec:urgency-to-interval-theory}, we compute the interval as

\[
    \widetilde{I}_t = I_{\max} - (I_{\max} - I_{\min})f(u),
\]

and we consider the following alternatives for $f(u)$:

\begin{enumerate}
    \item the original linear mapping, $f(u) = u$;
    \item a smoothstep mapping, $f(u) = 3u^2 - 2u^3$;
    \item a power mapping, $f(u) = u^p$, with $p=0.5$ and $p=2.0$;
    \item a normalized logistic mapping with steepness $12$ and midpoint $m \in \{0.4, 0.6\}$;
    \item an exponential ease-out mapping, $f(u)=\frac{1-e^{-4u}}{1-e^{-4}}$.
\end{enumerate}

For the logistic mapping,
\[
    f(u)=\frac{\tilde f(u)-\tilde f(0)}{\tilde f(1)-\tilde f(0)},
    \qquad \tilde f(u)=\frac{1}{1+e^{-12(u-m)}}.
\]

We also consider a geometric rule that decays exponentially with urgency:
$\widetilde{I}_t=I_{\min}(I_{\max}/I_{\min})^{1-u}$.

To isolate the mapping, we compute one urgency trace for CloudPerfTrace Task~9
CPU utilization ($10.3 \times 10^6$ points) and replay it through each mapping.
We report sample ratio, NRMSE, peak recall, correlation, and max gap. The results are
summarized in Table~\ref{tab:urgency-mapping}.

\begin{table}[H]
    \centering
    \footnotesize
    \renewcommand{\arraystretch}{1.08}
    \setlength{\tabcolsep}{4pt}
    \begin{tabular}{@{}r l r r r r r@{}}
        \hline
        ID & Mapping              & $r\downarrow$    & NRMSE$\downarrow$  & $R_{5\%}\uparrow$ & $\rho\uparrow$ & $g_{\max}\downarrow$ \\
        \hline
        3b & power ($p=2.0$)      & 18.7\% & 0.0105 & 29.8\%    & 0.938  & 20         \\
        1  & linear               & 23.7\% & 0.0087 & 37.7\%    & 0.958  & 20         \\
        3a & power ($p=0.5$)      & 32.3\% & 0.0071 & 50.3\%    & 0.972  & 20         \\
        2  & smoothstep           & 33.0\% & 0.0064 & 50.9\%    & 0.977  & 20         \\
        4b & logistic ($m{=}0.6$) & 35.6\% & 0.0059 & 54.8\%    & 0.980  & 20         \\
        6  & geometric            & 43.6\% & 0.0054 & 65.4\%    & 0.983  & 20         \\
        5  & exp. ease-out        & 51.3\% & 0.0044 & 76.0\%    & 0.989  & 20         \\
        4a & logistic ($m{=}0.4$) & 52.6\% & 0.0035 & 79.7\%    & 0.993  & 20         \\
        \hline
    \end{tabular}
    \caption{Urgency-to-interval ablation on CloudPerfTrace Task~9 CPU utilization ($10.3\times10^6$ points), ordered by $r$. $\downarrow$: lower is better; $\uparrow$: higher is better.}
    \label{tab:urgency-mapping}
\end{table}

All mappings reach the same
observed maximum gap ($g_{\max}=20$). The power mapping with $p=2.0$ (3b) is the
most conservative, since squaring urgency reduces its value. The linear mapping
(1) selects 5.0 percentage points more of the trace and improves reconstruction
quality and peak recall. More aggressive mappings improve fidelity but at a
substantial sampling cost: for example, smoothstep (2) lowers NRMSE by $26\%$
with $39\%$ more samples. The logistic mapping with $m=0.6$ (4b) is the most
reasonable compromise, lowering NRMSE by $32\%$ at the cost of $50\%$ more
samples, while $m=0.4$ provides the strongest reconstruction but requires
sampling roughly every other point. Thus, when data reduction is more
important, the linear mapping is a reasonable default; more aggressive mappings
are better when higher fidelity is required. In all subsequent experiments, we
use the default linear mapping to avoid introducing additional hyperparameters.

\subsection{CloudPerfTrace}
\label{subsec:cloudperftrace}

\begin{table}[t]
    \footnotesize
    \renewcommand{\arraystretch}{1.08}
    \setlength{\tabcolsep}{4pt}
    \begin{tabular}{p{3cm} r r r r r}
        \hline
        Method & $r\downarrow$ & NRMSE$\downarrow$ & $R_{5\%}\uparrow$
               & $\rho\uparrow$ & $g_{\max}\downarrow$ \\
        \hline
        \multicolumn{6}{@{}l}{\makecell[l]{Redis, egress throughput --- {\scriptsize \texttt{task 5 | tr\_self[38]} --- $1,604,068$ pts.}}} \\
        \hline
        \ourtool           & 38.4\% & 0.0129 & 55.6\%  & 0.581 & 20 \\
        Periodic ($5/13$)  & 38.5\% & 0.0127 & 38.5\%  & 0.622 & 3  \\
        Huang-inspired     & 88.3\% & 0.0046 & 91.3\%  & 0.955 & 5  \\
        Magalhaes-inspired & 9.7\%  & 0.0158 & 10.7\%  & 0.299 & 20 \\
        \hline

        \multicolumn{6}{@{}l}{\makecell[l]{WebSearch, total ctx. sw. --- {\scriptsize \texttt{task 6 | tr\_self[21]} --- $1,007,616$ pts.}}} \\
        \hline
        \ourtool           & 42.8\% & 0.0487 & 56.2\%  & 0.797 & 20 \\
        Periodic ($3/7$)   & 42.9\% & 0.0355 & 42.9\%  & 0.899 & 3  \\
        Huang-inspired     & 87.4\% & 0.0087 & 98.7\%  & 0.994 & 5  \\
        Magalhaes-inspired & 10.1\% & 0.0678 & 19.1\%  & 0.574 & 20 \\
        \hline

        \multicolumn{6}{@{}l}{\makecell[l]{HBase, block write latency --- {\scriptsize \texttt{task 11 | tr\_self[51]} --- $599,177$ pts.}}} \\
        \hline
        \ourtool           & 74.0\% & 0.0056 & 97.2\%  & 0.700 & 20 \\
        Periodic ($20/27$) & 74.1\% & 0.0082 & 74.1\%  & 0.389 & 2  \\
        Huang-inspired     & 97.1\% & 0.0002 & 100.0\% & 1.000 & 5  \\
        Magalhaes-inspired & 15.7\% & 0.0097 & 30.9\%  & 0.161 & 20 \\
        \hline
        \multicolumn{6}{@{}l}{\makecell[l]{MinIO, block read throughput --- {\scriptsize \texttt{task 14 | tr\_self[47]} --- $612,236$ pts.}}} \\
        \hline
        \ourtool           & 57.7\% & 0.0453 & 96.3\%  & 0.878 & 20 \\
        Periodic ($15/26$) & 57.7\% & 0.0743 & 57.7\%  & 0.689 & 2  \\
        Huang-inspired     & 89.9\% & 0.0005 & 100.0\% & 1.000 & 5  \\
        Magalhaes-inspired & 9.4\%  & 0.0828 & 15.1\%  & 0.598 & 20 \\
        \hline

        \multicolumn{6}{@{}l}{\makecell[l]{Flink, resident memory --- {\scriptsize \texttt{task 16 | tr\_self[22]} --- $2,329,388$ pts.}}} \\
        \hline
        \ourtool           & 12.9\% & 0.0216 & 39.2\%  & 0.960 & 20 \\
        Periodic ($4/31$)  & 12.9\% & 0.0450 & 12.9\%  & 0.827 & 8  \\
        Huang-inspired     & 43.5\% & 0.0094 & 75.3\%  & 0.992 & 5  \\
        Magalhaes-inspired & 10.2\% & 0.0443 & 19.2\%  & 0.834 & 20 \\
        \hline
    \end{tabular}
    \centering
    \caption{CloudPerfTrace results for the four evaluated methods. Each fixed $N/M$ baseline is within 0.1 percentage points of \ourtool's budget. Fixed-baseline quality metrics are averaged over all $M$ phases; $g_{\max}$ is the worst across phases. $\downarrow$: lower is better; $\uparrow$: higher is better.}
    \label{tab:cloudperftrace}
    \vspace{-1em}
\end{table}

We run the \ourtool pipeline on a set of five CloudPerfTrace traces
covering different end-host workloads\footnote{Flink: a stream processing framework that processes data in real time - \url{https://flink.apache.org/}; MinIO: an Amazon S3-compatible object storage server - \url{https://min.io/}; HBase: a distributed big data store - \url{https://hbase.apache.org/}; WebSearch: generic web browsing; Redis: an in-memory key-value store - \url{https://redis.io/}.} and signal structures. We compare
the resulting adaptive tracker against a deterministic periodic baseline and two adaptive baselines inspired by adaptive monitoring methods from the literature.

The first baseline performs fixed periodic sampling, selecting $N$ points every
$M$ steps, spaced as evenly as possible. First, we run \ourtool on the full
trace to determine its sample ratio $r$. We then choose $N/M$ within 0.1
percentage points of $r$ and run all $M$ phases of the periodic policy.  We
average the quality metrics across phases and report the worst maximum gap. This
isolates sample placement at approximately the same number of observations.

We also adapt two prior monitoring approaches to scalar signals, using them as diagnostic baselines. We take inspiration from the methods in Section~\ref{sec:soa}:
Huang~\cite{huangEfficientStrategyOnline2019} and
Magalhaes~\cite{magalhaesAdaptiveProfilingRootCause2011}. Huang-inspired divides
the trace into windows of $n=64$ points, estimates the Haar sparsity fraction of
the previous window, and uses it to determine the next window's temporal sample
budget.  Magalhaes-inspired halves the interval when an outlier is found and
doubles it after a sequence of stable sampled observations. The original method
performs adaptation by correlating responses with the workload itself. We
replace this trigger with a simple $z$-score threshold.

Table~\ref{tab:cloudperftrace} shows the results with all four algorithms run
with default parameters. The first question is whether adaptive placement helps
when the number of observations is fixed. The results are mixed. \ourtool
consistently improves reconstruction quality on Flink, MinIO, and HBase. At
essentially identical budgets, \ourtool increases $\rho$ and reduces NRMSE
by $52\%$, $39\%$, and $31.7\%$ on Flink, MinIO, and HBase, respectively.
However, reconstruction quality drops on WebSearch and Redis: $\rho$ falls from $0.899$ to $0.797$ and from $0.622$ to $0.581$, respectively.
On the other hand, \ourtool improves peak recall over periodic sampling across
all traces: for example, on Flink it improves from $12.9\%$ to $39.2\%$. In
other words, while sampling the same number of points, \ourtool retains more
than three times as many peaks as the fixed baseline. The reported maximum gap
$g_{\max}$ reflects this allocation: fixed periodic sampling spreads the budget
evenly across the trace, with maximum gaps of $2$--$8$ ticks, while \ourtool
concentrates samples around changes and allows gaps of up to $20$ ticks during
calmer periods.

The second question is how \ourtool compares to other adaptive policies. When
run with their default parameters, the three adaptive methods reach different
sampling rates because they react to different evidence. Huang-inspired
evaluates the sparsity of the previous window and allocates a budget for the
next one. This approach often leads to higher sample rates ($43.5\%$--$97.1\%$). Conversely, Magalhaes-inspired halves its interval after a
sampled outlier and doubles it after repeated stable observations.  This results
in lower sample rates ($9.4\%$--$15.7\%$). \ourtool instead
updates its urgency as new samples arrive and adjusts its sampling interval,
leading to more balanced sampling rates ($12.9\%$--$74.0\%$).  These different
sampling rates are also reflected in reconstruction quality: at their default
configurations, Huang-inspired has the lowest NRMSE and highest correlation on
all five traces while sampling much more, whereas Magalhaes-inspired samples
least and has the highest NRMSE and lowest correlation. These default values
therefore do not provide a same-cost comparison.

We next compare peak retention over a wider range of sampling rates. For each
adaptive method, we vary the minimum allowed interval from 1 to 20 while fixing
the maximum at 20, leaving the method-specific logic unchanged. Then, we
compare each method's top-$5\%$ peak recall with that of periodic sampling at the
same realized sample ratio $r$, using linear interpolation between periodic
points. The resulting difference, $\Delta_{\mathrm{per}}$, measures how much
adaptive sample placement gains over uniform placement at the same sampling
cost.

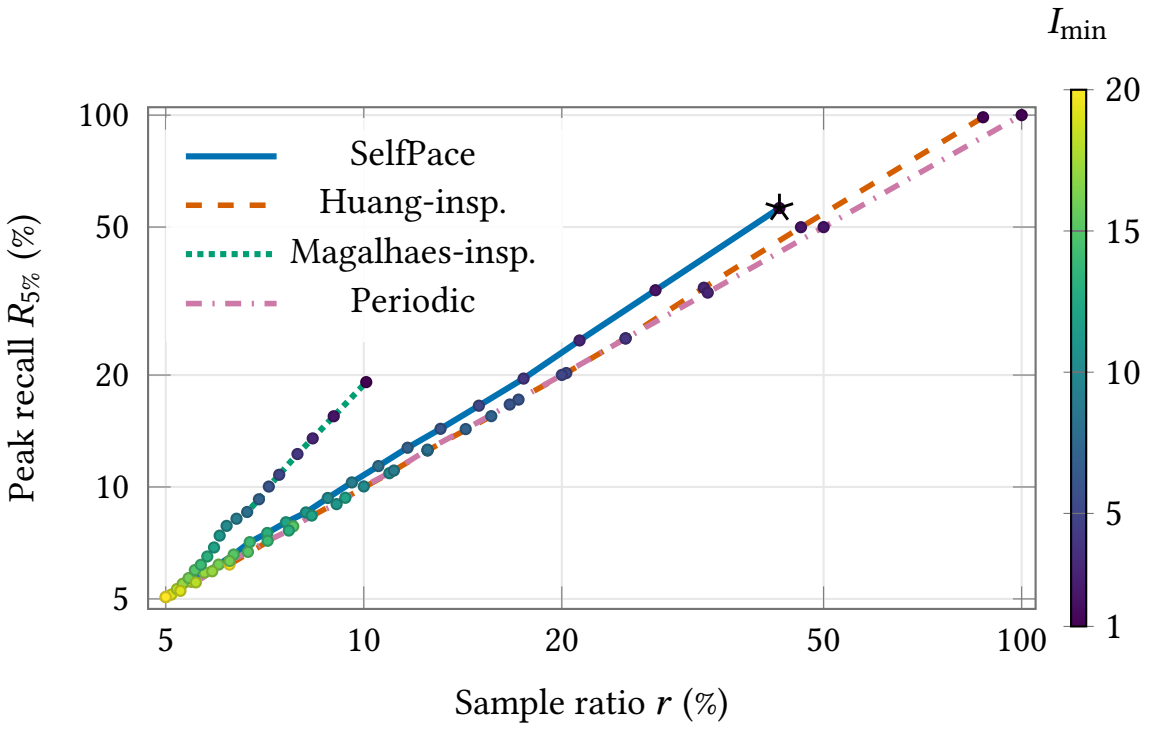
\begin{figure}[t]
    \centering
\begin{tikzpicture}
\definecolor{cOF}{HTML}{0072B2}
\definecolor{cHuang}{HTML}{D55E00}
\definecolor{cMag}{HTML}{009E73}
\definecolor{cPeriodic}{HTML}{CC79A7}
\begin{axis}[
    width=0.88\columnwidth,
    height=4.9cm,
    xmode=log,
    ymode=log,
    log basis x=10,
    log basis y=10,
    xmin=4.7, xmax=105,
    ymin=4.7, ymax=105,
    xtick={5,10,20,50,100},
    ytick={5,10,20,50,100},
    xticklabels={5,10,20,50,100},
    yticklabels={5,10,20,50,100},
    xlabel={Sample ratio $r$ (\%)},
    ylabel={Peak recall $R_{5\%}$ (\%)},
    grid=major,
    major grid style={draw=black!9},
    axis line style={black!55},
    tick style={black!55},
    tick label style={font=\scriptsize},
    label style={font=\scriptsize},
    legend style={
        font=\scriptsize,
        draw=none,
        fill=white,
        fill opacity=0.88,
        text opacity=1,
        at={(0.02,0.98)},
        anchor=north west,
        row sep=-1pt,
    },
    point meta min=1,
    point meta max=20,
    colormap/viridis,
    colorbar,
    colorbar style={
        at={(1.04,0.5)},
        anchor=west,
        width=0.10cm,
        height=3.55cm,
        ytick={1,5,10,15,20},
        title={$I_{\min}$},
        title style={font=\scriptsize},
        tick label style={font=\scriptsize},
    },
    clip=false,
]

\addplot[cOF,solid,line width=1.15pt,mark=none]
    table[x=sample_pct,y=recall_pct] {drawable/data/websearch_involuntary_ctx_switches__selfpace.dat};
\addlegendentry{\ourtoolname}
\addplot[cHuang,dashed,line width=1.05pt,mark=none]
    table[x=sample_pct,y=recall_pct] {drawable/data/websearch_involuntary_ctx_switches__huang_wavelet_rate_inspired.dat};
\addlegendentry{Huang-insp.}
\addplot[cMag,densely dotted,line width=1.15pt,mark=none]
    table[x=sample_pct,y=recall_pct] {drawable/data/websearch_involuntary_ctx_switches__magalhaes_truncated_exponential_inspired.dat};
\addlegendentry{Magalhaes-insp.}
\addplot[cPeriodic,dash dot,line width=1.05pt,mark=none]
    table[x=sample_pct,y=recall_pct] {drawable/data/websearch_involuntary_ctx_switches__periodic.dat};
\addlegendentry{Periodic}

\addplot[
    only marks, scatter, scatter src=explicit,
    mark=*, mark size=0.95pt,
    scatter/@pre marker code/.append style={/tikz/draw=cOF,/tikz/line width=0.30pt},
    forget plot,
] table[x=sample_pct,y=recall_pct,meta=min_interval]
    {drawable/data/websearch_involuntary_ctx_switches__selfpace.dat};
\addplot[
    only marks, scatter, scatter src=explicit,
    mark=*, mark size=0.95pt,
    scatter/@pre marker code/.append style={/tikz/draw=cHuang,/tikz/line width=0.30pt},
    forget plot,
] table[x=sample_pct,y=recall_pct,meta=min_interval]
    {drawable/data/websearch_involuntary_ctx_switches__huang_wavelet_rate_inspired.dat};
\addplot[
    only marks, scatter, scatter src=explicit,
    mark=*, mark size=0.95pt,
    scatter/@pre marker code/.append style={/tikz/draw=cMag,/tikz/line width=0.30pt},
    forget plot,
] table[x=sample_pct,y=recall_pct,meta=min_interval]
    {drawable/data/websearch_involuntary_ctx_switches__magalhaes_truncated_exponential_inspired.dat};
\addplot[
    only marks, scatter, scatter src=explicit,
    mark=*, mark size=0.95pt,
    scatter/@pre marker code/.append style={/tikz/draw=cPeriodic,/tikz/line width=0.30pt},
    forget plot,
] table[x=sample_pct,y=recall_pct,meta=min_interval]
    {drawable/data/websearch_involuntary_ctx_switches__periodic.dat};
\addplot[only marks,mark=star,mark size=2.7pt,draw=black,fill=white,line width=0.55pt,forget plot]
    coordinates {(42.834756,56.242557)};

\end{axis}
\end{tikzpicture}
     \caption{Sample ratio versus top-$5\%$ peak recall on WebSearch (log-log axes). Dot color encodes the minimum allowed interval $I_{\min}$; the star marks \ourtool's paper-default configuration.}
    \label{fig:cloudperftrace-tradeoff}
    \Description{A single-panel plot for WebSearch showing sample ratio on the
    horizontal axis and top-5 percent peak recall on the vertical axis. Four
    colored and differently patterned lines show \ourtool, Huang-inspired,
    Magalhaes-inspired, and periodic sampling. Colored dots mark the measured
    sweep inputs, and a star marks \ourtool's default operating point.}
\end{figure}

\begin{table}[t]
    \footnotesize
    \centering
    \setlength{\tabcolsep}{5pt}
    \begin{tabular}{lrrr}
        \hline
        Trace & \ourtoolshort & Huang & Magal. \\
        \hline
        Redis     & \textbf{1.7} & 0.0 & 0.2 \\
        WebSearch & 1.7 & 0.8 & \textbf{2.2} \\
        HBase     & \textbf{1.8} & 0.0 & 1.3 \\
        MinIO     & \textbf{4.0} & 0.8 & 2.6 \\
        Flink     & \textbf{5.7} & 2.8 & 2.1 \\
        \hline
    \end{tabular}
    \caption{Average peak-recall difference $\Delta_{\mathrm{per}}$ from
    periodic sampling at the same sample ratio $r$, in percentage points, using
    linear interpolation between periodic points. Higher is better.}
    \label{tab:cloudperftrace-periodic-delta}
    \vspace{-0.8em}
\end{table}

Table~\ref{tab:cloudperftrace-periodic-delta} reports this comparison across all
five traces. \ourtool improves over periodic sampling on every trace at the
top-$5\%$ threshold, and for its default point, no
tested adaptive configuration both samples less and retains more peaks on any of
the five traces. Repeating the calculation for top-$1\%$, $2\%$, $10\%$, and
$20\%$ peaks yields similar results, with more variation at $1\%$ and $2\%$.

Figure~\ref{fig:cloudperftrace-tradeoff} focuses on WebSearch, the only trace in
which Magalhaes-inspired has a larger average $\Delta_{\mathrm{per}}$ than
\ourtool. The figure shows the trade-off
between sample ratio and top-$5\%$ peak recall for all four algorithms. All
Magalhaes-inspired runs sample quite sparsely and extract comparatively more
peaks than periodic sampling. Huang-inspired exceeds \ourtool's peak recall
only after sampling about $80\%$ of the trace. Between these two regions,
\ourtool retains more peaks than either adaptive baseline.

\begin{figure*}[t]
    \centering
\begin{tikzpicture}
\pgfplotstableread{
385000 80.9293594360
385001 138.5360107422
385002 143.9241943359
385003 110.4190444946
385004 67.8054962158
385005 69.3978652954
385006 193.9282531738
385007 201.0736846924
385008 193.9071197510
385009 228.4448547363
385010 222.8981933594
385011 141.1094360352
385012 209.6751403809
385013 162.6687927246
385014 105.8974380493
385015 91.1869201660
385016 117.6096267700
385017 95.3377914429
385018 61.6930313110
385019 77.4266815186
385020 62.5667457581
385021 91.4478683472
385022 132.2797851562
385023 78.2527008057
385024 97.7735519409
385025 117.5469894409
385026 139.8125305176
385027 132.3811798096
385028 70.8253097534
385029 77.3273544312
385030 110.2586746216
385031 64.0806884766
385032 145.5862121582
385033 137.2021331787
385034 89.2713775635
385035 74.1894760132
385036 98.6720733643
385037 110.3979797363
385038 46.1791915894
385039 129.7303619385
385040 96.1103668213
385041 129.2628631592
385042 84.7989196777
385043 71.0991210938
385044 121.0628280640
385045 177.9525451660
385046 219.0762023926
385047 162.4011230469
385048 148.1731567383
385049 59.9562416077
385050 106.0811080933
385051 122.7665710449
385052 104.4503402710
385053 109.6025390625
385054 112.3990554810
385055 45.5142631531
385056 84.6717681885
385057 124.6232910156
385058 79.9862136841
385059 152.7347717285
385060 113.5063705444
385061 111.8290863037
385062 124.8735198975
385063 51.0341758728
385064 56.8410873413
385065 131.3308868408
385066 109.0981903076
385067 72.3024520874
385068 48.6917304993
385069 20.9479103088
385070 3.1645655632
385071 0.0000000000
385072 20.7549114227
385073 0.0000000000
385074 0.0000000000
385075 0.0000000000
385076 0.0000000000
385077 0.0000000000
385078 0.0000000000
385079 0.0000000000
385080 0.0000000000
385081 0.0000000000
385082 0.0000000000
385083 0.0000000000
385084 0.0000000000
385085 0.0000000000
385086 0.0000000000
385087 0.0000000000
385088 0.0000000000
385089 0.0000000000
385090 0.0000000000
385091 0.0000000000
385092 0.0000000000
385093 0.0000000000
385094 0.0000000000
385095 0.0000000000
385096 0.0000000000
385097 0.0000000000
385098 0.0000000000
385099 0.0000000000
385100 0.0000000000
385101 0.0000000000
385102 0.0000000000
385103 0.0000000000
385104 0.0000000000
385105 0.0000000000
385106 0.0000000000
385107 0.0000000000
385108 0.0000000000
385109 0.0000000000
385110 0.0000000000
385111 0.0000000000
385112 0.0000000000
385113 0.0000000000
385114 0.0000000000
385115 0.0000000000
385116 0.0000000000
385117 0.0000000000
385118 0.0000000000
385119 0.0000000000
385120 0.0000000000
385121 0.0000000000
385122 0.0000000000
385123 0.0000000000
385124 0.0000000000
385125 0.0000000000
385126 0.0000000000
385127 0.0000000000
385128 0.0000000000
385129 0.0000000000
385130 0.0000000000
385131 0.0000000000
385132 0.0000000000
385133 0.0000000000
385134 0.0000000000
385135 0.0000000000
385136 0.0000000000
385137 0.0000000000
385138 0.0000000000
385139 0.0000000000
385140 0.0000000000
385141 0.0000000000
385142 0.0000000000
385143 0.0000000000
385144 0.0000000000
385145 0.0000000000
385146 0.0000000000
385147 0.0000000000
385148 0.0000000000
385149 0.0000000000
385150 0.0000000000
385151 0.0000000000
385152 0.0000000000
385153 0.0000000000
385154 0.0000000000
385155 0.0000000000
385156 0.0000000000
385157 0.0000000000
385158 0.0000000000
385159 0.0000000000
385160 0.0000000000
385161 0.0000000000
385162 0.0000000000
385163 0.0000000000
385164 0.2259067297
385165 0.8841230273
385166 0.0000000000
385167 0.0000000000
385168 0.0000000000
385169 0.0000000000
385170 0.0000000000
385171 0.0000000000
385172 0.0000000000
385173 0.0000000000
385174 0.0000000000
385175 0.0000000000
385176 0.0000000000
385177 0.0000000000
385178 0.6588335037
385179 0.4494076967
385180 0.0000000000
385181 0.0000000000
385182 0.0000000000
385183 0.1193350852
385184 0.9894704819
385185 0.0973220021
385186 0.0000000000
385187 0.0000000000
385188 0.0000000000
385189 0.0000000000
385190 0.0000000000
385191 0.0000000000
385192 0.0000000000
385193 0.0000000000
385194 0.0000000000
385195 0.0000000000
385196 0.0000000000
385197 0.0000000000
385198 0.0000000000
385199 0.0000000000
385200 11.6218557358
385201 63.1927032471
385202 182.1052246094
385203 395.2441406250
385204 110.5808334351
385205 19.6202449799
385206 19.3533458710
385207 239.5096130371
385208 377.4506530762
385209 216.9676971436
385210 154.0211181641
385211 317.4704895020
385212 334.3919067383
385213 469.9855041504
385214 248.9406890869
385215 213.0106201172
385216 220.2353973389
385217 124.1590728760
385218 179.6423187256
385219 390.2680664062
385220 141.4203186035
385221 235.9332122803
385222 355.6039123535
385223 644.0172729492
385224 1177.6223144531
385225 1568.8151855469
385226 1593.2407226562
385227 1613.2308349609
385228 2072.7504882812
385229 1658.5017089844
385230 1687.0725097656
385231 1621.9693603516
385232 1551.3243408203
385233 1539.9914550781
385234 1304.4810791016
385235 1327.3653564453
385236 1689.5261230469
385237 993.1333618164
385238 1092.3243408203
385239 1246.7899169922
385240 1587.0058593750
385241 1082.5412597656
385242 1202.1859130859
385243 1300.2725830078
385244 971.8367309570
385245 648.6954956055
385246 803.9579467773
385247 1421.5629882812
385248 1189.8315429688
385249 969.3751220703
385250 931.2573852539
385251 1114.1854248047
385252 1060.1180419922
385253 882.9967651367
385254 850.9821777344
385255 859.5991210938
385256 733.5123291016
385257 245.1212158203
385258 1144.9526367188
385259 882.8007812500
385260 998.1423950195
385261 1049.0087890625
385262 942.2852783203
385263 806.8530883789
385264 563.5647583008
385265 860.9024047852
385266 774.2192382812
385267 777.3349609375
385268 702.0121459961
385269 746.7274780273
385270 705.0308227539
385271 700.3383178711
385272 697.0007934570
385273 539.0767211914
385274 558.4529418945
385275 781.7172851562
385276 660.5714111328
385277 383.7622375488
385278 580.5823364258
385279 776.1873779297
385280 690.8211669922
385281 612.6469116211
385282 730.4532470703
385283 645.4041748047
385284 506.3066711426
385285 463.5547180176
385286 483.7778625488
385287 726.1919555664
385288 746.9794311523
385289 555.5662841797
385290 539.1968383789
385291 691.7064208984
385292 498.1038818359
385293 351.7431335449
385294 658.7326660156
385295 672.2026367188
385296 628.6398315430
385297 582.1400146484
385298 491.8195800781
385299 540.8543701172
385300 699.2863159180
385301 630.5951538086
385302 627.8069458008
385303 678.8203735352
385304 545.5343017578
385305 534.4590454102
385306 538.5765991211
385307 546.9760131836
385308 495.9703369141
385309 397.8797912598
385310 427.9211730957
385311 592.3318481445
385312 435.3943786621
385313 474.7902832031
385314 480.0258789062
385315 582.8007812500
385316 536.5620117188
385317 403.7107849121
385318 398.1802978516
385319 498.8523254395
385320 499.6387023926
385321 647.4111938477
385322 491.5330810547
385323 504.0485839844
385324 513.0000000000
385325 430.9834899902
385326 426.4242248535
385327 484.7409057617
385328 437.7954711914
385329 377.2662963867
385330 540.3408813477
385331 492.0486450195
385332 389.6988830566
385333 350.1648559570
385334 421.9479064941
385335 465.4838867188
385336 489.2532348633
385337 534.9659423828
385338 506.8913879395
385339 401.4498596191
385340 361.7886352539
385341 605.8051147461
385342 500.7745056152
385343 408.0618896484
385344 414.4897766113
385345 453.1780700684
385346 443.7190551758
385347 365.9218139648
385348 291.9091186523
385349 406.1522521973
385350 423.6715087891
385351 400.9764099121
385352 408.3055114746
385353 383.7033691406
385354 346.6414184570
385355 355.7650146484
385356 398.6408081055
385357 418.6417846680
385358 462.4188537598
385359 353.1002502441
385360 326.1730346680
385361 484.6438293457
385362 594.9188842773
385363 549.1541137695
385364 428.1331787109
385365 358.5477905273
385366 482.2257080078
385367 358.4387207031
385368 355.1864624023
385369 359.5373229980
385370 392.1924743652
385371 387.6742553711
385372 374.6205749512
385373 411.8120727539
385374 405.3053588867
385375 314.2848510742
385376 410.5393371582
385377 390.8767089844
385378 422.0831909180
385379 409.9322814941
385380 371.1208190918
385381 377.2455139160
385382 411.7119750977
385383 386.8477172852
385384 416.6823120117
385385 432.0018615723
385386 351.8179016113
385387 446.8489685059
385388 403.3293762207
385389 348.8979492188
385390 400.3316345215
385391 430.9347839355
385392 388.2438964844
385393 205.0198211670
385394 518.7123413086
385395 422.3069763184
385396 248.3088836670
385397 207.0275726318
385398 127.6841506958
385399 11.5365524292
385400 0.0000000000
385401 80.0746612549
385402 0.0000000000
385403 0.0000000000
385404 0.2788417935
385405 0.8329792023
385406 0.0000000000
385407 0.0000000000
385408 0.0000000000
385409 0.0000000000
385410 0.0000000000
385411 0.0000000000
385412 0.0000000000
385413 0.0000000000
385414 0.0000000000
385415 0.0000000000
385416 0.0000000000
385417 0.0000000000
385418 0.0000000000
385419 0.0000000000
385420 0.0000000000
385421 0.0000000000
385422 0.2383915037
385423 0.8748958111
385424 0.0000000000
385425 0.0000000000
385426 0.0000000000
385427 0.0000000000
385428 0.0000000000
385429 0.0000000000
385430 0.0000000000
385431 0.0000000000
385432 0.0000000000
385433 0.0000000000
385434 45.9973220825
385435 791.3621215820
385436 1961.4499511719
385437 1660.0710449219
385438 594.6586914062
385439 199.9922790527
385440 116.6890182495
385441 266.1784667969
385442 117.1356430054
385443 184.1929779053
385444 223.6532897949
385445 235.4821929932
385446 358.4456481934
385447 371.2744140625
385448 177.9319000244
385449 126.5311431885
385450 257.9279174805
385451 391.6411132812
385452 205.6050567627
385453 123.0880813599
385454 183.7310180664
385455 225.7970275879
385456 146.0982360840
385457 69.4560699463
385458 286.9794616699
385459 141.5053863525
385460 158.4990844727
385461 194.2189483643
385462 139.6731414795
385463 71.9137496948
385464 81.7482757568
385465 122.7163314819
385466 62.6576690674
385467 17.8325309753
385468 86.2459793091
385469 280.3529052734
385470 163.7157745361
385471 80.2149353027
385472 109.3165054321
385473 197.2077789307
385474 253.0798339844
385475 99.5087585449
385476 77.2939605713
385477 86.6566314697
385478 32.8744201660
385479 50.4168014526
385480 109.5389785767
385481 102.6852569580
385482 41.8843574524
385483 46.6213531494
385484 88.8569869995
385485 73.5088043213
385486 204.4309387207
385487 113.1654052734
385488 101.6951141357
385489 84.9540176392
385490 37.8285713196
385491 50.7552986145
385492 49.5608673096
385493 31.2990112305
385494 92.4909515381
385495 34.9157104492
385496 43.6344375610
385497 52.8349113464
385498 77.4202804565
385499 75.9068298340
385500 45.6870651245
}\cloudperfraw
\pgfplotstableread{
385000 88.1973094940
385001 138.5360107422
385002 124.4775276184
385003 110.4190444946
385004 67.8054962158
385005 69.3978652954
385006 135.2357749939
385007 201.0736846924
385008 214.7592697144
385009 228.4448547363
385010 222.8981933594
385011 141.1094360352
385012 209.6751403809
385013 157.7862892151
385014 105.8974380493
385015 111.7535324097
385016 117.6096267700
385017 95.3377914429
385018 61.6930313110
385019 77.4266815186
385020 62.5667457581
385021 91.4478683472
385022 132.2797851562
385023 78.2527008057
385024 97.7735519409
385025 117.5469894409
385026 139.8125305176
385027 132.3811798096
385028 104.8542671204
385029 77.3273544312
385030 110.2586746216
385031 64.0806884766
385032 145.5862121582
385033 137.2021331787
385034 89.2713775635
385035 74.1894760132
385036 98.6720733643
385037 110.3979797363
385038 46.1791915894
385039 129.7303619385
385040 96.1103668213
385041 129.2628631592
385042 84.7989196777
385043 71.0991210938
385044 121.0628280640
385045 177.9525451660
385046 219.0762023926
385047 162.4011230469
385048 148.1731567383
385049 59.9562416077
385050 106.0811080933
385051 122.7665710449
385052 104.4503402710
385053 109.6025390625
385054 112.3990554810
385055 98.5354118347
385056 84.6717681885
385057 82.3289909363
385058 79.9862136841
385059 152.7347717285
385060 113.5063705444
385061 111.8290863037
385062 124.8735198975
385063 51.0341758728
385064 56.8410873413
385065 131.3308868408
385066 101.8166694641
385067 72.3024520874
385068 46.6251811981
385069 20.9479103088
385070 3.1645655632
385071 0.0000000000
385072 20.7549114227
385073 0.0000000000
385074 0.0000000000
385075 0.0000000000
385076 0.0000000000
385077 0.0000000000
385078 0.0000000000
385079 0.0000000000
385080 0.0000000000
385081 0.0000000000
385082 0.0000000000
385083 0.0000000000
385084 0.0000000000
385085 0.0000000000
385086 0.0000000000
385087 0.0000000000
385088 0.0000000000
385089 0.0000000000
385090 0.0000000000
385091 0.0000000000
385092 0.0000000000
385093 0.0000000000
385094 0.0000000000
385095 0.0000000000
385096 0.0000000000
385097 0.0000000000
385098 0.0000000000
385099 0.0000000000
385100 0.0000000000
385101 0.0000000000
385102 0.0000000000
385103 0.0000000000
385104 0.0000000000
385105 0.0000000000
385106 0.0000000000
385107 0.0000000000
385108 0.0000000000
385109 0.0000000000
385110 0.0000000000
385111 0.0000000000
385112 0.0000000000
385113 0.0000000000
385114 0.0000000000
385115 0.0000000000
385116 0.0000000000
385117 0.0000000000
385118 0.0000000000
385119 0.0000000000
385120 0.0000000000
385121 0.0000000000
385122 0.0000000000
385123 0.0000000000
385124 0.0000000000
385125 0.0000000000
385126 0.0000000000
385127 0.0000000000
385128 0.0000000000
385129 0.0000000000
385130 0.0000000000
385131 0.0000000000
385132 0.0000000000
385133 0.0000000000
385134 0.0000000000
385135 0.0000000000
385136 0.0000000000
385137 0.0000000000
385138 0.0000000000
385139 0.0000000000
385140 0.0000000000
385141 0.0000000000
385142 0.0000000000
385143 0.0000000000
385144 0.0000000000
385145 0.0000000000
385146 0.0000000000
385147 0.0000000000
385148 0.0000000000
385149 0.0000000000
385150 0.0000000000
385151 0.0000000000
385152 0.0000000000
385153 0.0000000000
385154 0.0000000000
385155 0.0000000000
385156 0.0000000000
385157 0.0000000000
385158 0.0000000000
385159 0.0000000000
385160 0.0000000000
385161 0.0000000000
385162 0.0000000000
385163 0.0000000000
385164 0.0000000000
385165 0.0000000000
385166 0.0000000000
385167 0.0000000000
385168 0.0000000000
385169 0.0000000000
385170 0.0000000000
385171 0.0000000000
385172 0.0761131140
385173 0.1522262280
385174 0.2283393420
385175 0.3044524560
385176 0.3805655700
385177 0.4566786839
385178 0.5327917979
385179 0.6089049119
385180 0.6850180259
385181 0.7611311399
385182 0.8372442539
385183 0.9133573679
385184 0.9894704819
385185 0.9187940189
385186 0.8481175559
385187 0.7774410929
385188 0.7067646299
385189 0.6360881669
385190 0.5654117039
385191 0.4947352409
385192 0.4240587779
385193 0.3533823150
385194 0.2827058520
385195 0.2120293890
385196 0.1413529260
385197 0.0706764630
385198 0.0000000000
385199 23.8851361956
385200 47.7702723912
385201 71.6554085868
385202 95.5405447824
385203 119.4256809780
385204 143.3108171735
385205 167.1959533691
385206 191.0810895647
385207 214.9662257603
385208 238.8513619559
385209 262.7364981515
385210 286.6216343471
385211 310.5067705427
385212 334.3919067383
385213 323.4520517985
385214 312.5121968587
385215 301.5723419189
385216 290.6324869792
385217 279.6926320394
385218 268.7527770996
385219 257.8129221598
385220 246.8730672201
385221 235.9332122803
385222 465.4828160604
385223 695.0324198405
385224 924.5820236206
385225 1154.1316274007
385226 1383.6812311808
385227 1613.2308349609
385228 1615.4154663086
385229 1617.6000976562
385230 1619.7847290039
385231 1621.9693603516
385232 1516.1399332682
385233 1410.3105061849
385234 1304.4810791016
385235 1497.0036010742
385236 1689.5261230469
385237 1390.9252319336
385238 1092.3243408203
385239 1246.7899169922
385240 1587.0058593750
385241 1082.5412597656
385242 1202.1859130859
385243 1300.2725830078
385244 971.8367309570
385245 648.6954956055
385246 803.9579467773
385247 1421.5629882812
385248 1189.8315429688
385249 969.3751220703
385250 931.2573852539
385251 1114.1854248047
385252 1060.1180419922
385253 882.9967651367
385254 850.9821777344
385255 859.5991210938
385256 733.5123291016
385257 245.1212158203
385258 1144.9526367188
385259 882.8007812500
385260 998.1423950195
385261 1049.0087890625
385262 942.2852783203
385263 806.8530883789
385264 563.5647583008
385265 860.9024047852
385266 774.2192382812
385267 777.3349609375
385268 702.0121459961
385269 746.7274780273
385270 723.5328979492
385271 700.3383178711
385272 653.0431925456
385273 605.7480672201
385274 558.4529418945
385275 609.5121765137
385276 660.5714111328
385277 699.1100667318
385278 737.6487223307
385279 776.1873779297
385280 760.9426676432
385281 745.6979573568
385282 730.4532470703
385283 668.7844009399
385284 607.1155548096
385285 545.4467086792
385286 483.7778625488
385287 507.7073364258
385288 531.6368103027
385289 555.5662841797
385290 623.6363525391
385291 691.7064208984
385292 680.7151692708
385293 669.7239176432
385294 658.7326660156
385295 617.0043945312
385296 575.2761230469
385297 533.5478515625
385298 491.8195800781
385299 538.0781046549
385300 584.3366292318
385301 630.5951538086
385302 654.7077636719
385303 678.8203735352
385304 632.0724487305
385305 585.3245239258
385306 538.5765991211
385307 517.2734680176
385308 495.9703369141
385309 461.9457550049
385310 427.9211730957
385311 592.3318481445
385312 435.3943786621
385313 457.7101287842
385314 480.0258789062
385315 454.5875142415
385316 429.1491495768
385317 403.7107849121
385318 464.6358871460
385319 525.5609893799
385320 586.4860916138
385321 647.4111938477
385322 602.6074625651
385323 557.8037312826
385324 513.0000000000
385325 469.7121124268
385326 426.4242248535
385327 410.0382486979
385328 393.6522725423
385329 377.2662963867
385330 381.4104919434
385331 385.5546875000
385332 389.6988830566
385333 414.5874710083
385334 439.4760589600
385335 464.3646469116
385336 489.2532348633
385337 512.5636108398
385338 535.8739868164
385339 559.1843627930
385340 582.4947387695
385341 605.8051147461
385342 567.6483535767
385343 529.4915924072
385344 491.3348312378
385345 453.1780700684
385346 441.4216156006
385347 429.6651611328
385348 417.9087066650
385349 406.1522521973
385350 394.2500854492
385351 382.3479187012
385352 370.4457519531
385353 358.5435852051
385354 346.6414184570
385355 370.6415405273
385356 394.6416625977
385357 418.6417846680
385358 387.8188680013
385359 356.9959513346
385360 326.1730346680
385361 460.5459594727
385362 594.9188842773
385363 511.5260314941
385364 428.1331787109
385365 404.9016927083
385366 381.6702067057
385367 358.4387207031
385368 369.6899719238
385369 380.9412231445
385370 392.1924743652
385371 395.4706954956
385372 398.7489166260
385373 402.0271377563
385374 405.3053588867
385375 399.6079355876
385376 393.9105122884
385377 388.2130889893
385378 382.5156656901
385379 376.8182423910
385380 371.1208190918
385381 381.9391261509
385382 392.7574332101
385383 403.5757402693
385384 414.3940473284
385385 425.2123543876
385386 436.0306614467
385387 446.8489685059
385388 443.7812194824
385389 440.7134704590
385390 437.6457214355
385391 434.5779724121
385392 431.5102233887
385393 428.4424743652
385394 425.3747253418
385395 422.3069763184
385396 375.4149613712
385397 328.5229464240
385398 281.6309314768
385399 234.7389165295
385400 187.8469015823
385401 140.9548866351
385402 94.0628716879
385403 47.1708567407
385404 0.2788417935
385405 0.2323681613
385406 0.1858945290
385407 0.1394208968
385408 0.0929472645
385409 0.0464736323
385410 0.0000000000
385411 0.0000000000
385412 0.0000000000
385413 0.0000000000
385414 0.0000000000
385415 0.0000000000
385416 0.0000000000
385417 0.0000000000
385418 0.0000000000
385419 0.0000000000
385420 0.0000000000
385421 0.0000000000
385422 0.0000000000
385423 0.0000000000
385424 0.0000000000
385425 0.0000000000
385426 0.0000000000
385427 0.0000000000
385428 0.0000000000
385429 0.0000000000
385430 131.8936869303
385431 263.7873738607
385432 395.6810607910
385433 527.5747477214
385434 659.4684346517
385435 791.3621215820
385436 643.5196609497
385437 495.6772003174
385438 347.8347396851
385439 199.9922790527
385440 172.3734003703
385441 144.7545216878
385442 117.1356430054
385443 170.3944664001
385444 223.6532897949
385445 291.0494689941
385446 358.4456481934
385447 371.2744140625
385448 177.9319000244
385449 126.5311431885
385450 257.9279174805
385451 391.6411132812
385452 205.6050567627
385453 123.0880813599
385454 183.7310180664
385455 225.7970275879
385456 146.0982360840
385457 69.4560699463
385458 286.9794616699
385459 141.5053863525
385460 167.8621673584
385461 194.2189483643
385462 133.0663490295
385463 71.9137496948
385464 81.7482757568
385465 122.7163314819
385466 62.6576690674
385467 17.8325309753
385468 86.2459793091
385469 280.3529052734
385470 163.7157745361
385471 80.2149353027
385472 109.3165054321
385473 197.2077789307
385474 253.0798339844
385475 99.5087585449
385476 77.2939605713
385477 86.6566314697
385478 32.8744201660
385479 50.4168014526
385480 109.5389785767
385481 102.6852569580
385482 41.8843574524
385483 46.6213531494
385484 88.8569869995
385485 73.5088043213
385486 204.4309387207
385487 113.1654052734
385488 101.6951141357
385489 84.9540176392
385490 37.8285713196
385491 50.7552986145
385492 49.5608673096
385493 31.2990112305
385494 92.4909515381
385495 34.9157104492
385496 43.6344375610
385497 52.8349113464
385498 77.4202804565
385499 75.9068298340
385500 91.0108375549
}\cloudperfreplay
\pgfplotstableread{
385000 0.9346358585
385001 0.9607815151
385002 0.9607815151
385003 0.9764689091
385004 0.9858813454
385005 0.9515288073
385006 0.9515288073
385007 0.9709172844
385008 0.9709172844
385009 0.9825503706
385010 0.9895302224
385011 0.9937181334
385012 0.9362308801
385013 0.9362308801
385014 0.9617385280
385015 0.9617385280
385016 0.9770431168
385017 0.9862258701
385018 0.9917355221
385019 0.9950413132
385020 0.9970247879
385021 0.9982148728
385022 0.9989289237
385023 0.9993573542
385024 0.9996144125
385025 0.9997686475
385026 0.9998611885
385027 0.9599167131
385028 0.9599167131
385029 0.9759500279
385030 0.9855700167
385031 0.9913420100
385032 0.9948052060
385033 0.9968831236
385034 0.9981298742
385035 0.9988779245
385036 0.9993267547
385037 0.9995960528
385038 0.9997576317
385039 0.9998545790
385040 0.9999127474
385041 0.9999476484
385042 0.9999685891
385043 0.9999811534
385044 0.9999886921
385045 0.9999932152
385046 0.9999959291
385047 0.9999975575
385048 0.9999985345
385049 0.9999991207
385050 0.9999994724
385051 0.9999996835
385052 0.9999998101
385053 0.9799998860
385054 0.9479999316
385055 0.9479999316
385056 0.9667422011
385057 0.9667422011
385058 0.9800453207
385059 0.9880271924
385060 0.9928163154
385061 0.9956897893
385062 0.9974138736
385063 0.9984483241
385064 0.9990689945
385065 0.9394413967
385066 0.9394413967
385067 0.9636648380
385068 0.9636648380
385069 0.9781989028
385070 0.9869193417
385071 0.9921516050
385072 0.9952909630
385073 0.9971745778
385074 0.9583047467
385075 0.9583047467
385076 0.8989828480
385077 0.8989828480
385078 0.8989828480
385079 0.8309897088
385080 0.8309897088
385081 0.8309897088
385082 0.8309897088
385083 0.7785938253
385084 0.7785938253
385085 0.7785938253
385086 0.7785938253
385087 0.7785938253
385088 0.7471562952
385089 0.7471562952
385090 0.7471562952
385091 0.7471562952
385092 0.7471562952
385093 0.7471562952
385094 0.7082937771
385095 0.7082937771
385096 0.7082937771
385097 0.7082937771
385098 0.7082937771
385099 0.7082937771
385100 0.7082937771
385101 0.6649762663
385102 0.6649762663
385103 0.6649762663
385104 0.6649762663
385105 0.6649762663
385106 0.6649762663
385107 0.6649762663
385108 0.6189857598
385109 0.6189857598
385110 0.6189857598
385111 0.6189857598
385112 0.6189857598
385113 0.6189857598
385114 0.6189857598
385115 0.6189857598
385116 0.5713914559
385117 0.5713914559
385118 0.5713914559
385119 0.5713914559
385120 0.5713914559
385121 0.5713914559
385122 0.5713914559
385123 0.5713914559
385124 0.5713914559
385125 0.5228348735
385126 0.5228348735
385127 0.5228348735
385128 0.5228348735
385129 0.5228348735
385130 0.5228348735
385131 0.5228348735
385132 0.5228348735
385133 0.5228348735
385134 0.5228348735
385135 0.4737009241
385136 0.4737009241
385137 0.4737009241
385138 0.4737009241
385139 0.4737009241
385140 0.4737009241
385141 0.4737009241
385142 0.4737009241
385143 0.4737009241
385144 0.4737009241
385145 0.4737009241
385146 0.4242205545
385147 0.4242205545
385148 0.4242205545
385149 0.4242205545
385150 0.4242205545
385151 0.4242205545
385152 0.4242205545
385153 0.4242205545
385154 0.4242205545
385155 0.4242205545
385156 0.4242205545
385157 0.4242205545
385158 0.3745323327
385159 0.3745323327
385160 0.3745323327
385161 0.3745323327
385162 0.3745323327
385163 0.3745323327
385164 0.3745323327
385165 0.3745323327
385166 0.3745323327
385167 0.3745323327
385168 0.3745323327
385169 0.3745323327
385170 0.3745323327
385171 0.3447193996
385172 0.3447193996
385173 0.3447193996
385174 0.3447193996
385175 0.3447193996
385176 0.3447193996
385177 0.3447193996
385178 0.3447193996
385179 0.3447193996
385180 0.3447193996
385181 0.3447193996
385182 0.3447193996
385183 0.3447193996
385184 0.3336342716
385185 0.3336342716
385186 0.3336342716
385187 0.3336342716
385188 0.3336342716
385189 0.3336342716
385190 0.3336342716
385191 0.3336342716
385192 0.3336342716
385193 0.3336342716
385194 0.3336342716
385195 0.3336342716
385196 0.3336342716
385197 0.3336342716
385198 0.3079628001
385199 0.3079628001
385200 0.3079628001
385201 0.3079628001
385202 0.3079628001
385203 0.3079628001
385204 0.3079628001
385205 0.3079628001
385206 0.3079628001
385207 0.3079628001
385208 0.3079628001
385209 0.3079628001
385210 0.3079628001
385211 0.3079628001
385212 0.5847776800
385213 0.5847776800
385214 0.5847776800
385215 0.5847776800
385216 0.5847776800
385217 0.5847776800
385218 0.5847776800
385219 0.5847776800
385220 0.5847776800
385221 0.7508666080
385222 0.7508666080
385223 0.7508666080
385224 0.7508666080
385225 0.7508666080
385226 0.7508666080
385227 0.8505199648
385228 0.8505199648
385229 0.8505199648
385230 0.8505199648
385231 0.9103119789
385232 0.9103119789
385233 0.9103119789
385234 0.9461871873
385235 0.9461871873
385236 0.9677123124
385237 0.9677123124
385238 0.9806273874
385239 0.9883764325
385240 0.9930258595
385241 0.9958155157
385242 0.9974893094
385243 0.9984935856
385244 0.9990961514
385245 0.9994576908
385246 0.9996746145
385247 0.9998047687
385248 0.9998828612
385249 0.9999297167
385250 0.9999578300
385251 0.9999746980
385252 0.9999848188
385253 0.9999908913
385254 0.9999945348
385255 0.9999967209
385256 0.9999980325
385257 0.9999988195
385258 0.9999992917
385259 0.9999995750
385260 0.9999997450
385261 0.9999998470
385262 0.9999999082
385263 0.9999999449
385264 0.9999999670
385265 0.9999999802
385266 0.9999999881
385267 0.9999999929
385268 0.9999999957
385269 0.9599999974
385270 0.9599999974
385271 0.8999999985
385272 0.8999999985
385273 0.8999999985
385274 0.9399999991
385275 0.9399999991
385276 0.9039999994
385277 0.9039999994
385278 0.9039999994
385279 0.8823999997
385280 0.8823999997
385281 0.8823999997
385282 0.8184399998
385283 0.8184399998
385284 0.8184399998
385285 0.8184399998
385286 0.8910639999
385287 0.8910639999
385288 0.8910639999
385289 0.9346383999
385290 0.9346383999
385291 0.9007830400
385292 0.9007830400
385293 0.9007830400
385294 0.8294698240
385295 0.8294698240
385296 0.8294698240
385297 0.8294698240
385298 0.8976818944
385299 0.8976818944
385300 0.8976818944
385301 0.9386091366
385302 0.9386091366
385303 0.9031654820
385304 0.9031654820
385305 0.9031654820
385306 0.9418992892
385307 0.9418992892
385308 0.9651395735
385309 0.9651395735
385310 0.9790837441
385311 0.9874502465
385312 0.9324701479
385313 0.9324701479
385314 0.8994820887
385315 0.8994820887
385316 0.8994820887
385317 0.8286892532
385318 0.8286892532
385319 0.8286892532
385320 0.8286892532
385321 0.8972135519
385322 0.8972135519
385323 0.8972135519
385324 0.9383281312
385325 0.9383281312
385326 0.9029968787
385327 0.9029968787
385328 0.9029968787
385329 0.8817981272
385330 0.8817981272
385331 0.8817981272
385332 0.8180788763
385333 0.8180788763
385334 0.8180788763
385335 0.8180788763
385336 0.7798473258
385337 0.7798473258
385338 0.7798473258
385339 0.7798473258
385340 0.7798473258
385341 0.8679083955
385342 0.8679083955
385343 0.8679083955
385344 0.8679083955
385345 0.8607450373
385346 0.8607450373
385347 0.8607450373
385348 0.8607450373
385349 0.8054470224
385350 0.8054470224
385351 0.8054470224
385352 0.8054470224
385353 0.8054470224
385354 0.8832682134
385355 0.8832682134
385356 0.8832682134
385357 0.8699609281
385358 0.8699609281
385359 0.8699609281
385360 0.9219765568
385361 0.9219765568
385362 0.9531859341
385363 0.9531859341
385364 0.9119115605
385365 0.9119115605
385366 0.9119115605
385367 0.8871469363
385368 0.8871469363
385369 0.8871469363
385370 0.8212881618
385371 0.8212881618
385372 0.8212881618
385373 0.8212881618
385374 0.7384228971
385375 0.7384228971
385376 0.7384228971
385377 0.7384228971
385378 0.7384228971
385379 0.7384228971
385380 0.6887037382
385381 0.6887037382
385382 0.6887037382
385383 0.6887037382
385384 0.6887037382
385385 0.6887037382
385386 0.6887037382
385387 0.6220247429
385388 0.6220247429
385389 0.6220247429
385390 0.6220247429
385391 0.6220247429
385392 0.6220247429
385393 0.6220247429
385394 0.6220247429
385395 0.5732148458
385396 0.5732148458
385397 0.5732148458
385398 0.5732148458
385399 0.5732148458
385400 0.5732148458
385401 0.5732148458
385402 0.5732148458
385403 0.5732148458
385404 0.7439289075
385405 0.7439289075
385406 0.7439289075
385407 0.7439289075
385408 0.7439289075
385409 0.7439289075
385410 0.8463573445
385411 0.8463573445
385412 0.8463573445
385413 0.8463573445
385414 0.9078144067
385415 0.9078144067
385416 0.9078144067
385417 0.9046886440
385418 0.9046886440
385419 0.9046886440
385420 0.8668131864
385421 0.8668131864
385422 0.8668131864
385423 0.8668131864
385424 0.8116879118
385425 0.8116879118
385426 0.8116879118
385427 0.8116879118
385428 0.8116879118
385429 0.7494527471
385430 0.7494527471
385431 0.7494527471
385432 0.7494527471
385433 0.7494527471
385434 0.7494527471
385435 0.8496716483
385436 0.8496716483
385437 0.8496716483
385438 0.8496716483
385439 0.9098029890
385440 0.9098029890
385441 0.9098029890
385442 0.9458817934
385443 0.9458817934
385444 0.9675290760
385445 0.9675290760
385446 0.9805174456
385447 0.9883104674
385448 0.9929862804
385449 0.9957917683
385450 0.9974750610
385451 0.9984850366
385452 0.9990910219
385453 0.9994546132
385454 0.9996727679
385455 0.9998036607
385456 0.9998821964
385457 0.9999293179
385458 0.9999575907
385459 0.9399745544
385460 0.9399745544
385461 0.9639847327
385462 0.9639847327
385463 0.9783908396
385464 0.9870345038
385465 0.9922207023
385466 0.9953324214
385467 0.9971994528
385468 0.9983196717
385469 0.9989918030
385470 0.9993950818
385471 0.9996370491
385472 0.9997822295
385473 0.9998693377
385474 0.9999216026
385475 0.9999529616
385476 0.9999717769
385477 0.9999830662
385478 0.9999898397
385479 0.9999939038
385480 0.9999963423
385481 0.9999978054
385482 0.9999986832
385483 0.9999992099
385484 0.9999995260
385485 0.9999997156
385486 0.9999998293
385487 0.9999998976
385488 0.9999999386
385489 0.9999999631
385490 0.9999999779
385491 0.9999999867
385492 0.9799999920
385493 0.9879999952
385494 0.9927999971
385495 0.9956799983
385496 0.9974079990
385497 0.9984447994
385498 0.9990668796
385499 0.9594401278
385500 0.9594401278
}\cloudperfurgency
\pgfplotstableread{
385001 138.5360107422
385003 110.4190444946
385004 67.8054962158
385005 69.3978652954
385007 201.0736846924
385009 228.4448547363
385010 222.8981933594
385011 141.1094360352
385012 209.6751403809
385014 105.8974380493
385016 117.6096267700
385017 95.3377914429
385018 61.6930313110
385019 77.4266815186
385020 62.5667457581
385021 91.4478683472
385022 132.2797851562
385023 78.2527008057
385024 97.7735519409
385025 117.5469894409
385026 139.8125305176
385027 132.3811798096
385029 77.3273544312
385030 110.2586746216
385031 64.0806884766
385032 145.5862121582
385033 137.2021331787
385034 89.2713775635
385035 74.1894760132
385036 98.6720733643
385037 110.3979797363
385038 46.1791915894
385039 129.7303619385
385040 96.1103668213
385041 129.2628631592
385042 84.7989196777
385043 71.0991210938
385044 121.0628280640
385045 177.9525451660
385046 219.0762023926
385047 162.4011230469
385048 148.1731567383
385049 59.9562416077
385050 106.0811080933
385051 122.7665710449
385052 104.4503402710
385053 109.6025390625
385054 112.3990554810
385056 84.6717681885
385058 79.9862136841
385059 152.7347717285
385060 113.5063705444
385061 111.8290863037
385062 124.8735198975
385063 51.0341758728
385064 56.8410873413
385065 131.3308868408
385067 72.3024520874
385069 20.9479103088
385070 3.1645655632
385071 0.0000000000
385072 20.7549114227
385073 0.0000000000
385074 0.0000000000
385076 0.0000000000
385079 0.0000000000
385083 0.0000000000
385088 0.0000000000
385094 0.0000000000
385101 0.0000000000
385108 0.0000000000
385116 0.0000000000
385125 0.0000000000
385135 0.0000000000
385146 0.0000000000
385158 0.0000000000
385171 0.0000000000
385184 0.9894704819
385198 0.0000000000
385212 334.3919067383
385221 235.9332122803
385227 1613.2308349609
385231 1621.9693603516
385234 1304.4810791016
385236 1689.5261230469
385238 1092.3243408203
385239 1246.7899169922
385240 1587.0058593750
385241 1082.5412597656
385242 1202.1859130859
385243 1300.2725830078
385244 971.8367309570
385245 648.6954956055
385246 803.9579467773
385247 1421.5629882812
385248 1189.8315429688
385249 969.3751220703
385250 931.2573852539
385251 1114.1854248047
385252 1060.1180419922
385253 882.9967651367
385254 850.9821777344
385255 859.5991210938
385256 733.5123291016
385257 245.1212158203
385258 1144.9526367188
385259 882.8007812500
385260 998.1423950195
385261 1049.0087890625
385262 942.2852783203
385263 806.8530883789
385264 563.5647583008
385265 860.9024047852
385266 774.2192382812
385267 777.3349609375
385268 702.0121459961
385269 746.7274780273
385271 700.3383178711
385274 558.4529418945
385276 660.5714111328
385279 776.1873779297
385282 730.4532470703
385286 483.7778625488
385289 555.5662841797
385291 691.7064208984
385294 658.7326660156
385298 491.8195800781
385301 630.5951538086
385303 678.8203735352
385306 538.5765991211
385308 495.9703369141
385310 427.9211730957
385311 592.3318481445
385312 435.3943786621
385314 480.0258789062
385317 403.7107849121
385321 647.4111938477
385324 513.0000000000
385326 426.4242248535
385329 377.2662963867
385332 389.6988830566
385336 489.2532348633
385341 605.8051147461
385345 453.1780700684
385349 406.1522521973
385354 346.6414184570
385357 418.6417846680
385360 326.1730346680
385362 594.9188842773
385364 428.1331787109
385367 358.4387207031
385370 392.1924743652
385374 405.3053588867
385380 371.1208190918
385387 446.8489685059
385395 422.3069763184
385404 0.2788417935
385410 0.0000000000
385414 0.0000000000
385417 0.0000000000
385420 0.0000000000
385424 0.0000000000
385429 0.0000000000
385435 791.3621215820
385439 199.9922790527
385442 117.1356430054
385444 223.6532897949
385446 358.4456481934
385447 371.2744140625
385448 177.9319000244
385449 126.5311431885
385450 257.9279174805
385451 391.6411132812
385452 205.6050567627
385453 123.0880813599
385454 183.7310180664
385455 225.7970275879
385456 146.0982360840
385457 69.4560699463
385458 286.9794616699
385459 141.5053863525
385461 194.2189483643
385463 71.9137496948
385464 81.7482757568
385465 122.7163314819
385466 62.6576690674
385467 17.8325309753
385468 86.2459793091
385469 280.3529052734
385470 163.7157745361
385471 80.2149353027
385472 109.3165054321
385473 197.2077789307
385474 253.0798339844
385475 99.5087585449
385476 77.2939605713
385477 86.6566314697
385478 32.8744201660
385479 50.4168014526
385480 109.5389785767
385481 102.6852569580
385482 41.8843574524
385483 46.6213531494
385484 88.8569869995
385485 73.5088043213
385486 204.4309387207
385487 113.1654052734
385488 101.6951141357
385489 84.9540176392
385490 37.8285713196
385491 50.7552986145
385492 49.5608673096
385493 31.2990112305
385494 92.4909515381
385495 34.9157104492
385496 43.6344375610
385497 52.8349113464
385498 77.4202804565
385499 75.9068298340
}\cloudperfsampled
\pgfplotstableread{
385001 138.5360107422
385003 110.4190444946
385007 201.0736846924
385009 228.4448547363
385011 141.1094360352
385014 105.8974380493
385016 117.6096267700
385018 61.6930313110
385019 77.4266815186
385021 91.4478683472
385022 132.2797851562
385024 97.7735519409
385025 117.5469894409
385029 77.3273544312
385030 110.2586746216
385032 145.5862121582
385033 137.2021331787
385035 74.1894760132
385036 98.6720733643
385038 46.1791915894
385039 129.7303619385
385041 129.2628631592
385042 84.7989196777
385044 121.0628280640
385045 177.9525451660
385047 162.4011230469
385048 148.1731567383
385050 106.0811080933
385051 122.7665710449
385056 84.6717681885
385058 79.9862136841
385060 113.5063705444
385061 111.8290863037
385063 51.0341758728
385064 56.8410873413
385067 72.3024520874
385069 20.9479103088
385071 0.0000000000
385072 20.7549114227
385184 0.9894704819
385212 334.3919067383
385221 235.9332122803
385234 1304.4810791016
385238 1092.3243408203
385239 1246.7899169922
385241 1082.5412597656
385242 1202.1859130859
385244 971.8367309570
385245 648.6954956055
385247 1421.5629882812
385248 1189.8315429688
385251 1114.1854248047
385254 850.9821777344
385255 859.5991210938
385257 245.1212158203
385258 1144.9526367188
385260 998.1423950195
385261 1049.0087890625
385264 563.5647583008
385266 774.2192382812
385267 777.3349609375
385274 558.4529418945
385279 776.1873779297
385286 483.7778625488
385289 555.5662841797
385298 491.8195800781
385301 630.5951538086
385306 538.5765991211
385308 495.9703369141
385311 592.3318481445
385314 480.0258789062
385321 647.4111938477
385324 513.0000000000
385329 377.2662963867
385336 489.2532348633
385341 605.8051147461
385354 346.6414184570
385360 326.1730346680
385362 594.9188842773
385367 358.4387207031
385380 371.1208190918
385404 0.2788417935
385410 0.0000000000
385435 791.3621215820
385439 199.9922790527
385444 223.6532897949
385446 358.4456481934
385448 177.9319000244
385449 126.5311431885
385451 391.6411132812
385452 205.6050567627
385454 183.7310180664
385455 225.7970275879
385457 69.4560699463
385458 286.9794616699
385461 194.2189483643
385463 71.9137496948
385465 122.7163314819
385466 62.6576690674
385468 86.2459793091
385469 280.3529052734
385471 80.2149353027
385472 109.3165054321
385474 253.0798339844
385475 99.5087585449
385477 86.6566314697
385478 32.8744201660
385480 109.5389785767
385481 102.6852569580
385483 46.6213531494
385484 88.8569869995
385486 204.4309387207
385487 113.1654052734
385489 84.9540176392
385490 37.8285713196
385493 31.2990112305
385494 92.4909515381
385496 43.6344375610
385497 52.8349113464
}\cloudperfanomaly
\pgfplotstableread{
385004 67.8054962158
385010 222.8981933594
385017 95.3377914429
385020 62.5667457581
385023 78.2527008057
385026 139.8125305176
385031 64.0806884766
385034 89.2713775635
385037 110.3979797363
385040 96.1103668213
385043 71.0991210938
385046 219.0762023926
385049 59.9562416077
385052 104.4503402710
385059 152.7347717285
385062 124.8735198975
385070 3.1645655632
385073 0.0000000000
385227 1613.2308349609
385243 1300.2725830078
385246 803.9579467773
385249 969.3751220703
385256 733.5123291016
385259 882.8007812500
385268 702.0121459961
385310 427.9211730957
385414 0.0000000000
385442 117.1356430054
385447 371.2744140625
385450 257.9279174805
385453 123.0880813599
385456 146.0982360840
385464 81.7482757568
385467 17.8325309753
385470 163.7157745361
385473 197.2077789307
385476 77.2939605713
385479 50.4168014526
385482 41.8843574524
385485 73.5088043213
385488 101.6951141357
385491 50.7552986145
385495 34.9157104492
385498 77.4202804565
}\cloudperfdrift

\begin{groupplot}[
    group style={group size=1 by 2, vertical sep=6pt},
    width=0.99\textwidth,
    xmin=385000,
    xmax=385500,
    xtick=\empty,
    grid=both,
    grid style={line width=0.1pt, draw=gray!20},
    major grid style={line width=0.2pt, draw=gray!35},
]

\nextgroupplot[
    height=0.15\textheight,
    ylabel={ctx switch./s},
    legend style={draw=none, fill=none, font=\scriptsize, legend columns=5, at={(0.5,1.02)}, anchor=south},
]
\addplot[blue!30, line width=0.35pt] table[x index=0, y index=1] \cloudperfraw;
\addlegendentry{raw trace}
\addplot[blue!70!white, dashed, line width=0.6pt] table[x index=0, y index=1] \cloudperfreplay;
\addlegendentry{interpolated replay}
\addplot[only marks, mark=*, mark size=1.2pt, blue!80!black] table[x index=0, y index=1] \cloudperfsampled;
\addlegendentry{sampled points}
\addplot[only marks, mark=square*, mark size=1.2pt, orange!90!black] table[x index=0, y index=1] \cloudperfanomaly;
\addlegendentry{outlier}
\addplot[only marks, mark=diamond*, mark size=2.0pt, purple!80!black] table[x index=0, y index=1] \cloudperfdrift;
\addlegendentry{drift reset}

\nextgroupplot[
    height=0.1\textheight,
    ylabel={Urgency},
    xlabel={Time},
    ymin=0,
    ymax=1.05,
]
\addplot[red!80!black, line width=0.8pt] table[x index=0, y index=1] \cloudperfurgency;

\end{groupplot}
\end{tikzpicture}
     \caption{CloudPerfTrace zoom for the WebSearch trace (indices 385000--385500). The raw signal is shown as a thin line, sampled points as dots, and the replay reconstruction as a dashed line. The bottom panel shows the urgency over time.}
    \label{fig:cloudperftrace-zoom}
    \Description{A two-panel figure showing a zoomed-in view of the WebSearch trace from CloudPerfTrace. The top panel shows the raw signal as a thin line, sampled points as dots, and the replay reconstruction as a dashed line. The bottom panel shows the urgency score over time, which rises and falls in response to changes in the signal.}
\end{figure*}
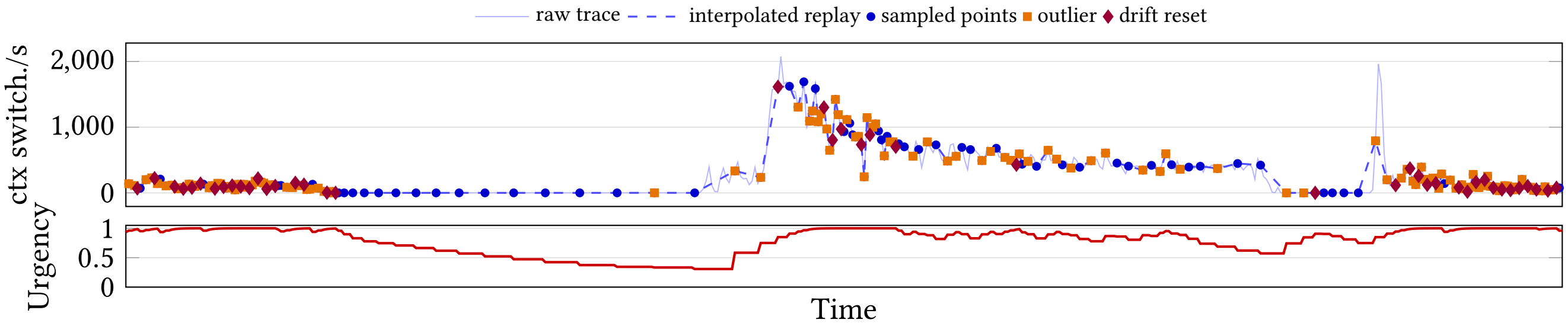

Finally, Figure~\ref{fig:cloudperftrace-zoom} visually shows how \ourtool adapts
its sampling interval to the WebSearch trace's dynamics. As the signal
alternates between calm and abrupt changes (top panel), the urgency (bottom
panel) rises and falls accordingly, which is then mapped to the sampling
interval.
\subsection{Cross-system comparison}
\label{subsec:dacapo}

We next ask how \ourtool compares with a policy that can also use
workload information. We use the adaptive runtime-monitoring approach of Mertz
and Nunes~\cite{mertzSoftwareRuntimeMonitoring2023}, using their released code.
In that work, the authors instrument a Java application to monitor per-request
heap allocation, and adaptively adjust the sampling rate based on the observed
throughput. We reproduce the policies evaluated in that work: uniform Bernoulli
sampling with $r=1/2$ (UNI), sampling inversely proportional to throughput
(INV), and their adaptive policy (ADP). First, we run full monitoring as a
reference execution, then run ADP to collect cycle boundaries\footnote{The
original paper established ``monitoring windows'' in which monitoring is either
enabled or disabled.}, and finally run the remaining policies. We connect
\ourtool online to the Java agent and observe only the per-request heap-delta
stream without providing any additional information. We rerun the same
experiments over five DaCapo workloads, ten times each, and report the mean and
standard deviation of the sampling ratio and RMSE\footnote{The original authors
compute the non-normalized RMSE on the \textit{per-request-type mean heap
allocation} reported from the JVM, against a ground truth obtained from a
fully monitored execution. Negative heap allocations are ignored in the RMSE
computation. To ensure a fair comparison, we carry over the same computation. However, results cannot be directly compared with the NRMSE used in the rest
of this paper.}.

\begin{table}[t!]
    \centering
    \footnotesize
    \renewcommand{\arraystretch}{1.08}
    \setlength{\tabcolsep}{3pt}
    \begin{tabular}{@{}l r r
            @{\hspace{4pt}}@{\hspace{4pt}}
            l r r@{}}
        \hline
        Method & $r$                                        & RMSE (KB)
               & Method                                     & $r$                    & RMSE (KB)              \\
        \hline

        \multicolumn{3}{@{}l}{\texttt{cassandra}}
               & \multicolumn{3}{l@{}}{\texttt{tradebeans}}                                                   \\
        \cline{1-3}\cline{4-6}

        ADP    & $26.4_{\pm1.3}\%$                          & $1{,}119.1_{\pm283.4}$
               & ADP                                        & $45.4_{\pm0.7}\%$      & $397.7_{\pm65.9}$      \\
        INV    & $28.0_{\pm0.8}\%$                          & $1{,}136.2_{\pm158.5}$
               & INV                                        & $18.9_{\pm1.0}\%$      & $389.4_{\pm82.5}$      \\
        UNI    & $50.0_{\pm0.0}\%$                          & $1{,}257.8_{\pm154.8}$
               & UNI                                        & $50.0_{\pm0.0}\%$      & $370.2_{\pm62.2}$      \\
        \ourtoolshort     & $70.7_{\pm0.4}\%$                          & $1{,}241.7_{\pm153.7}$
               & \ourtoolshort                                         & $25.9_{\pm0.6}\%$      & $356.3_{\pm81.5}$      \\

        \cline{1-3}\cline{4-6}
        \multicolumn{3}{@{}l}{\texttt{h2}}
               & \multicolumn{3}{l@{}}{\texttt{xalan}}                                                        \\
        \cline{1-3}\cline{4-6}

        ADP    & $43.6_{\pm0.7}\%$                          & $386.6_{\pm63.5}$
               & ADP                                        & $4.4_{\pm0.4}\%$       & $1{,}310.7_{\pm136.6}$ \\
        INV    & $17.8_{\pm0.9}\%$                          & $412.4_{\pm73.4}$
               & INV                                        & $18.0_{\pm0.2}\%$      & $1{,}447.8_{\pm175.9}$ \\
        UNI    & $50.0_{\pm0.0}\%$                          & $342.5_{\pm73.4}$
               & UNI                                        & $50.0_{\pm0.0}\%$      & $1{,}170.0_{\pm157.2}$ \\
        \ourtoolshort     & $22.1_{\pm0.5}\%$                          & $334.6_{\pm64.0}$
               & \ourtoolshort                                         & $22.6_{\pm0.3}\%$      & $1{,}077.2_{\pm169.6}$ \\

        \cline{1-3}\cline{4-6}
        \multicolumn{3}{@{}l}{\texttt{lusearch}}
               & \multicolumn{3}{l@{}}{}                                                                      \\
        \cline{1-3}

        ADP    & $49.8_{\pm0.1}\%$                          & $1{,}689.9_{\pm390.5}$
               &                                            &                        &                        \\
        INV    & $16.1_{\pm0.2}\%$                          & $3{,}651.2_{\pm557.7}$
               &                                            &                        &                        \\
        UNI    & $50.0_{\pm0.0}\%$                          & $3{,}514.4_{\pm858.6}$
               &                                            &                        &                        \\
        \ourtoolshort     & $100.0_{\pm0.0}\%$                         & $1{,}380.3_{\pm342.3}$
               &                                            &                        &                        \\

        \cline{1-3}
    \end{tabular}
    \caption{DaCapo memory-monitoring results over 10 repetitions.
        Cells report mean $\pm$ standard deviation for sampling ratio ($r$)
        and memory RMSE in KB.}
    \label{tab:dacapo-monitoring}
    \vspace{-0.2em}
\end{table}

Table~\ref{tab:dacapo-monitoring} shows what is gained and lost by sampling
adaptively without workload-specific information. These results depend
on whether the allocation stream itself provides \ourtool with enough information
to change the sampling rate. On \texttt{h2}, \ourtool backs off substantially
relative to UNI and ADP while obtaining the lowest RMSE among sampled policies;
INV has a lower sampling ratio than \ourtool, but its RMSE is $1.2\times$ \ourtool's. On
\texttt{tradebeans}, \ourtool samples more than INV and less than ADP ($25.9\%$)
and obtains the lowest RMSE ($356.3$ KB). On \texttt{xalan}, \ourtool cannot
match the low sampling ratio of ADP, but it achieves the lowest RMSE overall,
sampling 4.6 percentage points more than INV with $25.6\%$ lower RMSE. On
\texttt{cassandra} (a stress test for the JVM, as the allocation stream is very
heterogeneous), \ourtool behaves oppositely: it samples $70.7\%$ of requests,
$2.7\times$ the sampling ratio of ADP, but its RMSE is higher than ADP and INV
and only marginally lower than UNI.  \texttt{lusearch} exposes the main
limitation of \ourtool's design. This benchmark produces more than ten thousand
request types, all very noisy and alternating between positive and negative heap
deltas. Because the sampled stream rarely appears stable, urgency stays high and
\ourtool has little opportunity to increase its interval. As a result, \ourtool
converges to a sampling ratio of $100\%$, although it achieves an RMSE of
$1{,}380.3$ KB, lower than ADP's $1{,}689.9$ KB. The reason why $RMSE \neq 0$ at
full sampling is that it is computed against a separate execution. Thus, even
when \ourtool samples all requests, the observed heap deltas will differ from
the reference execution, as the JVM's allocation behavior is non-deterministic.

\section{Use case: I/O syscall monitoring}
\label{sec:io}

A possible bottleneck for I/O-intensive applications is the underlying storage
system: monitoring the rate of I/O-related system calls (e.g., \texttt{write},
\texttt{fsync}) can expose potential bottlenecks and help identify performance
issues~\cite{estevesDiagnosingApplicationsBehavior2023}. While using
technologies such as \ac{ebpf} to monitor I/O syscalls is efficient and
event-driven, polling the respective maps is what introduces
overhead~\cite{donascimentoTracerFilesCracking2024,liuUnderstandingPerformanceEBPF2024}.
This makes I/O syscall monitoring a useful test of whether adaptive polling
could translate into fewer \ac{ebpf} map reads, and how it would affect the
resulting tracking quality.

To instrument the I/O syscall rate, we connect \ourtool to an \ac{ebpf} probe
attached to the \texttt{sys\_enter\_write} and \texttt{sys\_enter\_fsync}
tracepoints, counting the number of \texttt{write} and \texttt{fsync} syscalls
issued by the process. Once the probe is attached, we run three representative
I/O-heavy workloads, each designed to exhibit different patterns
of I/O activity:

\begin{itemize}
    \item \textbf{pgbench}: A PostgreSQL instance running a sustained
    TPC-B-like workload with aggressive checkpoint settings
    (\texttt{checkpoint\_timeout=30s}, \texttt{fsync=on}). After an initial
    warm-up, the signal shows a sustained high syscall rate
    ($\sim$30\,000--40\,000) with minimal variability.
    \item \textbf{redis-benchmark}: A Redis instance in pure append-only-file
    (AOF) mode running a sustained 70\%/30\% write/read mix with
    \texttt{redis-benchmark}. The signal is highly variable, alternating between
    idle periods ($\sim$20--100) and burst periods ($\sim$7\,000--18\,000) as the
    AOF fsync mechanism triggers periodic write storms.
    \item \textbf{fio}: A storage benchmark with a deterministic 30-second
    three-phase cycle: \emph{calm} (8 KB writes, 20 IOPS), \emph{ramp}
    (64 KB writes, uncapped), and \emph{spike} (256 KB random writes,
    disk-bound), with syscall rates ranging from $\sim$50--100 to
    $\sim$5\,000.
\end{itemize}

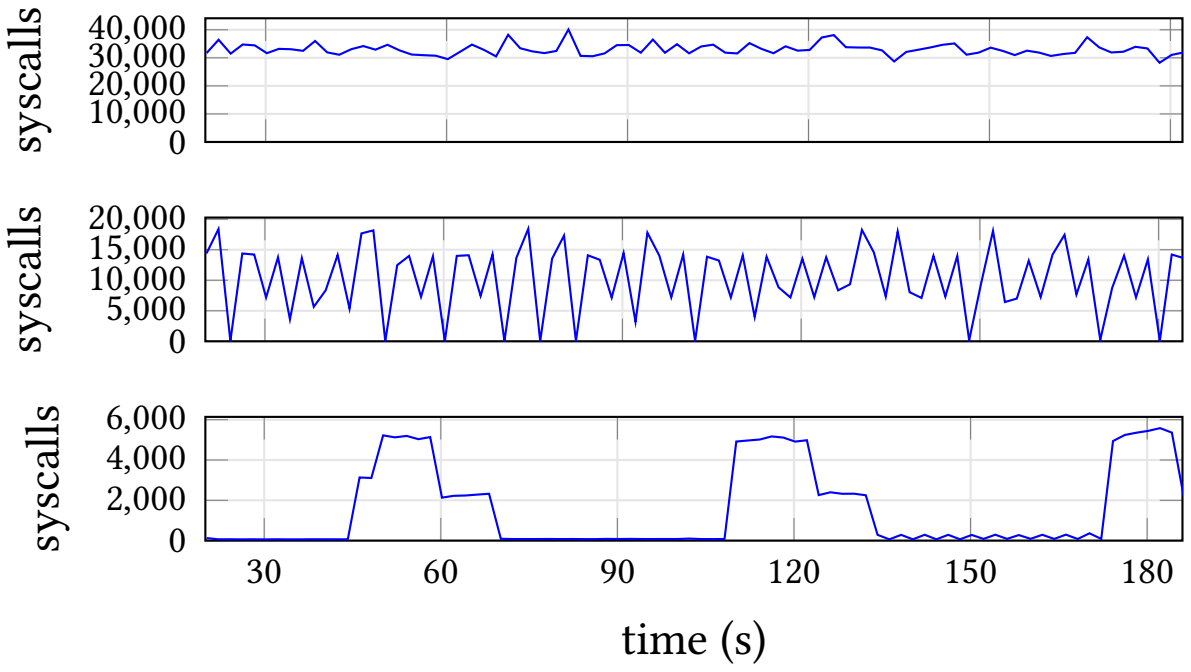
\begin{figure}[t]
    \centering
\begin{tikzpicture}
\begin{groupplot}[
    group style={
        group size=1 by 3,
        horizontal sep=1.2cm,
        vertical sep=0.5cm,
    },
    width=0.95\columnwidth,
    height=2.4cm,
    ymin=0,
    xlabel={time (s)},
    ylabel={syscalls},
    xtick distance=30,
    tick label style={font=\scriptsize},
    label style={font=\small},
    title style={font=\small, yshift=-2pt},
    no markers,
    every axis plot/.style={blue},
    scaled y ticks=false,
    yticklabel style={/pgf/number format/fixed},
    grid=major,
    grid style={gray!20},
]

\nextgroupplot[xmin=20, xmax=182, title={},xticklabels={},xlabel={}]
\addplot coordinates {
    (20.2,31691) (22.2,36438) (24.2,31496) (26.2,34753) (28.2,34433) (30.2,31652) (32.2,33194) (34.2,33062) (36.2,32486) (38.2,36000) (40.2,31942) (42.2,31096) (44.2,33075) (46.2,34192) (48.2,32905) (50.2,34652) (52.2,32646) (54.2,31169) (56.2,30936) (58.2,30754) (60.2,29535) (62.2,32108) (64.2,34712) (66.2,32822) (68.2,30499) (70.2,38220) (72.2,33413) (74.2,32304) (76.2,31679) (78.2,32448) (80.2,40091) (82.2,30695) (84.2,30567) (86.2,31582) (88.2,34510) (90.2,34569) (92.2,31824) (94.2,36504) (96.2,31804) (98.2,34854) (100.2,31602) (102.2,34041) (104.2,34690) (106.2,31835) (108.2,31569) (110.2,35247) (112.2,33192) (114.2,31635) (116.2,34107) (118.2,32561) (120.2,32816) (122.2,37240) (124.2,38113) (126.2,33783) (128.2,33673) (130.2,33650) (132.2,32638) (134.2,28703) (136.2,32096) (138.2,32878) (140.2,33689) (142.2,34631) (144.2,35126) (146.2,31114) (148.2,31850) (150.2,33623) (152.2,32467) (154.2,30977) (156.2,32548) (158.2,31869) (160.2,30673) (162.2,31347) (164.2,31770) (166.2,37343) (168.2,33714) (170.2,31914) (172.2,32168) (174.2,33927) (176.2,33342) (178.2,28236) (180.2,31037) (182.2,31926)
};

\nextgroupplot[xmin=20, xmax=184, title={},xticklabels={},xlabel={}]
\addplot coordinates {
    (20.2,14401) (22.2,18388) (24.2,41) (26.2,14380) (28.2,14213) (30.2,7180) (32.2,13767) (34.2,3593) (36.2,13620) (38.2,5645) (40.2,8355) (42.2,14139) (44.2,5361) (46.2,17674) (48.2,18174) (50.2,41) (52.2,12470) (54.2,13990) (56.2,7287) (58.2,13921) (60.2,41) (62.2,13991) (64.2,14096) (66.2,7435) (68.2,14241) (70.2,43) (72.2,13665) (74.2,18427) (76.2,43) (78.2,13544) (80.2,17315) (82.2,50) (84.2,14088) (86.2,13354) (88.2,7157) (90.2,14459) (92.2,3195) (94.2,17787) (96.2,14019) (98.2,7206) (100.2,14200) (102.2,43) (104.2,13856) (106.2,13230) (108.2,7186) (110.2,14060) (112.2,3985) (114.2,13853) (116.2,8853) (118.2,7174) (120.2,13522) (122.2,7238) (124.2,13763) (126.2,8348) (128.2,9341) (130.2,18247) (132.2,14563) (134.2,7333) (136.2,17966) (138.2,8048) (140.2,7102) (142.2,14006) (144.2,7329) (146.2,13968) (148.2,169) (150.2,9465) (152.2,18090) (154.2,6431) (156.2,7004) (158.2,13201) (160.2,7255) (162.2,14213) (164.2,17436) (166.2,7671) (168.2,13429) (170.2,232) (172.2,8751) (174.2,14028) (176.2,7189) (178.2,13429) (180.2,62) (182.2,14211) (184.2,13632)
};

\nextgroupplot[xmin=20, xmax=186, title={}]
\addplot coordinates {
    (20.2,127) (22.2,65) (24.2,67) (26.2,62) (28.2,66) (30.2,61) (32.2,66) (34.2,63) (36.2,63) (38.2,68) (40.2,66) (42.2,65) (44.2,64) (46.2,3133) (48.2,3106) (50.2,5222) (52.2,5124) (54.2,5194) (56.2,5033) (58.2,5138) (60.2,2133) (62.2,2223) (64.2,2239) (66.2,2284) (68.2,2325) (70.2,90) (72.2,79) (74.2,79) (76.2,78) (78.2,82) (80.2,77) (82.2,80) (84.2,75) (86.2,74) (88.2,86) (90.2,79) (92.2,86) (94.2,79) (96.2,79) (98.2,80) (100.2,79) (102.2,102) (104.2,77) (106.2,75) (108.2,81) (110.2,4917) (112.2,4968) (114.2,5017) (116.2,5170) (118.2,5112) (120.2,4913) (122.2,4981) (124.2,2259) (126.2,2398) (128.2,2323) (130.2,2328) (132.2,2252) (134.2,287) (136.2,64) (138.2,286) (140.2,65) (142.2,290) (144.2,65) (146.2,288) (148.2,65) (150.2,282) (152.2,85) (154.2,293) (156.2,87) (158.2,276) (160.2,89) (162.2,290) (164.2,84) (166.2,297) (168.2,81) (170.2,363) (172.2,85) (174.2,4941) (176.2,5241) (178.2,5355) (180.2,5446) (182.2,5581) (184.2,5358) (186.2,2207)
};

\end{groupplot}
\end{tikzpicture}     \caption{I/O syscall rate traces from representative runs, from top to
        bottom: PostgreSQL, Redis, and fio. The traces show write and fsync
        syscalls per 200~ms tick.}
    \label{fig:io-workloads}
    \Description{A three-panel figure showing representative I/O syscall rate
        traces from PostgreSQL, Redis, and fio workloads. Each panel shows the
        number of write and fsync syscalls per 200~ms tick, illustrating different
        patterns of I/O activity.}
\end{figure}

Figure~\ref{fig:io-workloads} shows representative traces from each workload.

\begin{table}[t]
    \centering
    \footnotesize
    \renewcommand{\arraystretch}{1.15}
    \setlength{\tabcolsep}{5pt}
    \begin{tabular}{@{}l r r r@{}}
        \hline
        Metric & \texttt{pgbench} & \makecell{\texttt{redis-}\\\texttt{benchmark}} & \texttt{fio} \\
        \hline
        Mean urgency ($\bar{u}$) & $0.579\!\pm\!0.042$ & $0.953\!\pm\!0.007$ & $0.911\!\pm\!0.009$ \\
        Sampling ratio ($r\downarrow$) & $34.6\!\pm\!2.4\%$ & $82.3\!\pm\!2.7\%$ & $75.3\!\pm\!2.9\%$ \\
        NRMSE$\downarrow$ & $0.038\!\pm\!0.007$ & $0.134\!\pm\!0.015$ & $0.072\!\pm\!0.008$ \\
        Correlation ($\rho\uparrow$) & $0.985\!\pm\!0.006$ & $0.923\!\pm\!0.018$ & $0.979\!\pm\!0.004$ \\
        Maximum gap ($g_{\max}\downarrow$) & $8.88\!\pm\!0.64$ & $3.23\!\pm\!0.61$ & $6.88\!\pm\!0.33$ \\
        \hline
    \end{tabular}
    \vspace{0.5em}
    \caption{I/O replay results: $\mu\pm\sigma$ over 40 runs. $\downarrow$: lower is better; $\uparrow$: higher is better.}
    \label{tab:io-results}
\end{table}

\subsection{Experimental design}

Each workload is evaluated over 40 runs of 180 seconds each, following
a 20-second workload warm-up. First, we collect a dense reference trace by reading the \ac{ebpf} map
every 200~ms. Then, we replay the saved trace through
\ourtool with $I_{\min}=1$ and $I_{\max}=10$, corresponding to intervals
between 200~ms and 2 seconds. The replay selects observations from the same
trace used by the fully sampled tracker, isolating the effect of sample
placement from differences between workload executions. For each run,
we record the tracking quality metrics defined in Section~\ref{subsec:metrics},
the sample ratio, and the mean urgency $\bar{u}$ over the run. The resulting
sample ratio represents the fraction of map reads that an online deployment
would retain.

\subsection{Results}
\label{subsec:io-results}

Table~\ref{tab:io-results} summarizes the results for the three workloads.
On PostgreSQL, the most stable workload, \ourtool skips $65.4\%$ of
observations while retaining a correlation of $0.985$ and NRMSE of $0.038$.
The mean run-level maximum gap ($g_{\max}=8.88$) is close to the configured
limit of 10 ticks and the mean urgency is moderate ($\bar{u}=0.579$). These two
metrics show that the sampler does noticeably back off during calm periods,
but the signal itself is not completely flat.

Redis shows contrasting behavior. Its short, irregular write storms leave
fewer intervals suitable for sparse observation: \ourtool samples $82.3\%$
of points, but has higher NRMSE ($0.134$) and lower correlation ($0.923$).
The mean urgency of $0.953$ and short maximum gap
($g_{\max}=3.23$, about 0.65 seconds) corroborate this.
In this scenario, the irregularity and unpredictability of the
bursts degrade overall tracking quality, even with a high sampling ratio.

The structured fio trace sits in the middle. \ourtool removes $24.7\%$ of
observations while retaining a correlation of $0.979$ and NRMSE of $0.072$.  The
mean urgency is high ($0.911$), but the maximum gap of $6.88$ ticks shows that
the controller can exploit the brief calm periods between bursts.
Taken together, these results show that the benefit depends on how much stable structure the signal contains.
\section{Use case: Kubernetes autoscaling}
\label{sec:k8s}

\ac{k8s} is a widely used container orchestration platform that provides
built-in support for horizontal pod autoscaling through the \ac{hpa}. The
\ac{hpa} automatically adjusts the number of replicas of a service based on the
evolution of an observed value, such as CPU utilization or a custom application
metric. While autoscaling is less time-sensitive than other monitoring tasks,
the \ac{hpa} still requires a sufficiently accurate and timely signal to make
the correct scaling decisions.

Default \ac{hpa} configurations rely on Metrics Server, which exposes CPU metrics at a fixed metric resolution. By default, Metrics Server collects
new measurements every 60 seconds, while the \ac{hpa} evaluates its metrics
every 15 seconds\footnote{\url{https://github.com/kubernetes-sigs/metrics-server/blob/master/FAQ.md\#how-often-metrics-are-scraped}}.
To evaluate whether adaptive sampling affects the \ac{hpa}'s ability to track
load changes, we implement a custom metrics adapter that exposes \ourtool's
latest sampled raw CPU value, holding it until the next sample.
The experiment reads a one-second reference stream; the sample ratio counts
selected metric updates, not physical reads.

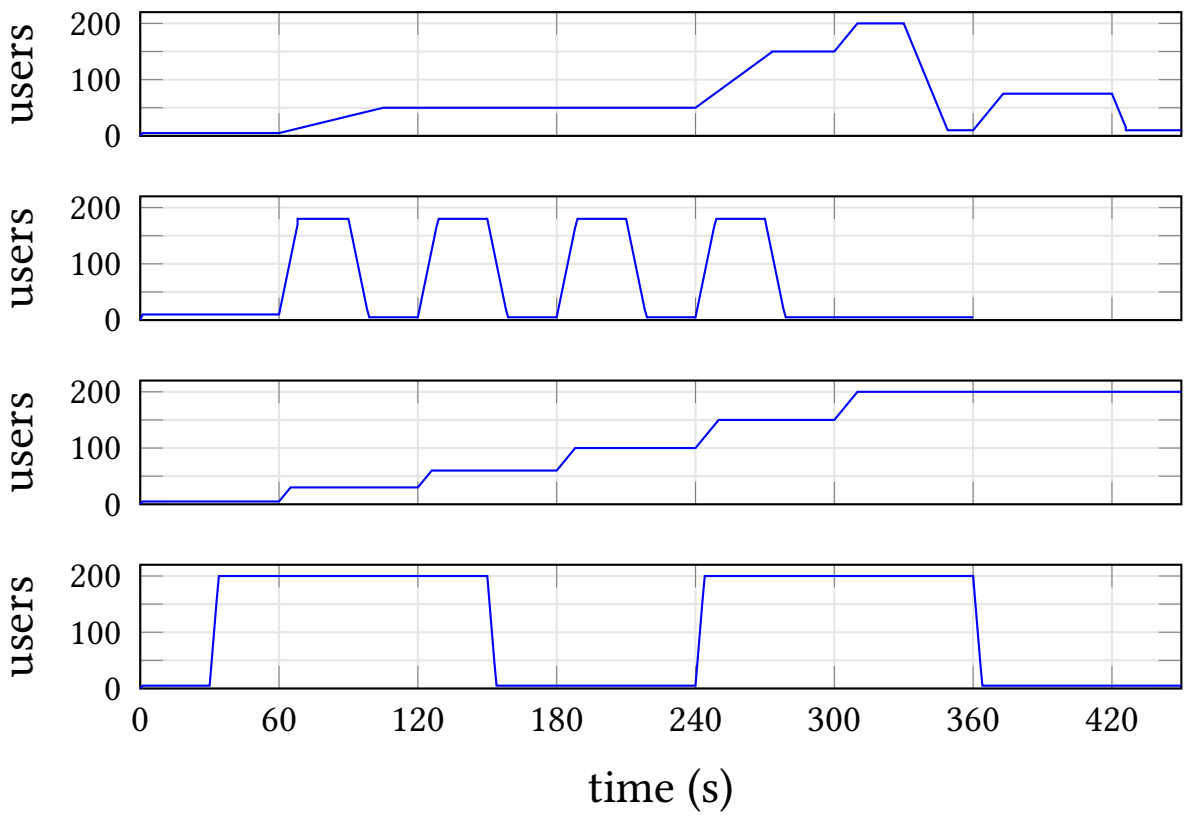
\begin{figure}[t!]
    \centering
\begin{tikzpicture}
\begin{groupplot}[
    group style={
        group size=1 by 4,
        vertical sep=0.4cm,
    },
    width=\columnwidth,
    height=2.4cm,
    xmin=0,
    xmax=450,
    ymin=0,
    ymax=220,
    xlabel={time (s)},
    ylabel={users},
    xtick distance=60,
    ytick distance=50,
    tick label style={font=\scriptsize},
    label style={font=\small},
    title style={font=\small, yshift=-2pt},
    yticklabel style={/pgf/number format/fixed},
    yticklabels={0,0,,100,,200},
    no markers,
    every axis plot/.style={blue},
    grid=major,
    grid style={gray!20},
]

\nextgroupplot[xmax=450, title={},xticklabels={},xlabel={}]
\addplot coordinates {
    (0,0) (1,5) (60,5) (61,6) (62,7) (63,8) (64,9) (65,10) (66,11) (67,12) (68,13) (69,14) (70,15) (71,16) (72,17) (73,18) (74,19) (75,20) (76,21) (77,22) (78,23) (79,24) (80,25) (81,26) (82,27) (83,28) (84,29) (85,30) (86,31) (87,32) (88,33) (89,34) (90,35) (91,36) (92,37) (93,38) (94,39) (95,40) (96,41) (97,42) (98,43) (99,44) (100,45) (101,46) (102,47) (103,48) (104,49) (105,50) (180,50) (240,50) (241,53) (242,56) (243,59) (244,62) (245,65) (246,68) (247,71) (248,74) (249,77) (250,80) (251,83) (252,86) (253,89) (254,92) (255,95) (256,98) (257,101) (258,104) (259,107) (260,110) (261,113) (262,116) (263,119) (264,122) (265,125) (266,128) (267,131) (268,134) (269,137) (270,140) (271,143) (272,146) (273,149) (273,150) (300,150) (301,155) (302,160) (303,165) (304,170) (305,175) (306,180) (307,185) (308,190) (309,195) (310,200) (330,200) (331,190) (332,180) (333,170) (334,160) (335,150) (336,140) (337,130) (338,120) (339,110) (340,100) (341,90) (342,80) (343,70) (344,60) (345,50) (346,40) (347,30) (348,20) (349,10) (360,10) (361,15) (362,20) (363,25) (364,30) (365,35) (366,40) (367,45) (368,50) (369,55) (370,60) (371,65) (372,70) (373,75) (420,75) (421,65) (422,55) (423,45) (424,35) (425,25) (426,15) (426,10) (450,10)
};

\nextgroupplot[xmax=450, title={},xticklabels={},xlabel={}]
\addplot coordinates {
    (0,0) (1,10) (60,10) (61,30) (62,50) (63,70) (64,90) (65,110) (66,130) (67,150) (68,170) (68,180) (90,180) (91,160) (92,140) (93,120) (94,100) (95,80) (96,60) (97,40) (98,20) (99,5) (120,5) (121,25) (122,45) (123,65) (124,85) (125,105) (126,125) (127,145) (128,165) (129,180) (150,180) (151,160) (152,140) (153,120) (154,100) (155,80) (156,60) (157,40) (158,20) (159,5) (180,5) (181,25) (182,45) (183,65) (184,85) (185,105) (186,125) (187,145) (188,165) (189,180) (210,180) (211,160) (212,140) (213,120) (214,100) (215,80) (216,60) (217,40) (218,20) (219,5) (240,5) (241,25) (242,45) (243,65) (244,85) (245,105) (246,125) (247,145) (248,165) (249,180) (270,180) (271,160) (272,140) (273,120) (274,100) (275,80) (276,60) (277,40) (278,20) (279,5) (300,5) (360,5)
};

\nextgroupplot[xmax=450,title={},xticklabels={},xlabel={}]
\addplot coordinates {
    (0,0) (1,5) (60,5) (61,10) (62,15) (63,20) (64,25) (65,30) (120,30) (121,35) (122,40) (123,45) (124,50) (125,55) (126,60) (180,60) (181,65) (182,70) (183,75) (184,80) (185,85) (186,90) (187,95) (188,100) (240,100) (241,105) (242,110) (243,115) (244,120) (245,125) (246,130) (247,135) (248,140) (249,145) (250,150) (300,150) (301,155) (302,160) (303,165) (304,170) (305,175) (306,180) (307,185) (308,190) (309,195) (310,200) (360,200) (450,200)
};

\nextgroupplot[xmax=450, title={}]
\addplot coordinates {
    (0,0) (1,5) (30,5) (31,55) (32,105) (33,155) (34,200) (150,200) (151,150) (152,100) (153,50) (154,5) (210,5) (240,5) (241,55) (242,105) (243,155) (244,200) (360,200) (361,150) (362,100) (363,50) (364,5) (420,5) (450,5)
};

\end{groupplot}
\end{tikzpicture}     \caption{Locust load shapes used in the HPA autoscaling experiment, from
    top to bottom: phased, oscillating, staircase, and flash crowd.}
    \label{fig:load-shapes}
    \Description{A four-panel figure showing the load shapes used in the HPA autoscaling experiment. From top to bottom, the panels illustrate phased, oscillating, staircase, and flash-crowd load profiles generated by Locust. The x-axis represents time in seconds, and the y-axis represents the number of users. The phased load shape shows multiple ramps, sustained phases, and drops. The oscillating load shape shows a series of bursts followed by idle periods. The staircase load shape shows a stepwise increase in load. The flash crowd load shape shows a sudden spike to maximum load followed by a return to idle, repeated twice.}
\end{figure}

\subsection{Experimental design}

We deploy a Minikube cluster (v1.30.0) on the same host used for the other
experiments, using a worker node with 6 vCPUs and 12 GB of RAM. We deploy an
\texttt{nginx} workload and configure an \ac{hpa} to scale the number of
replicas based on CPU usage. To trigger the \ac{hpa}, we generate
synthetic load using Locust~\cite{locustmaintainersLocustio2026}, a Python-based
load-testing tool. We use four load profiles designed to exercise different
autoscaling behaviors:

\begin{itemize}
    \item \textbf{Phased}: a sequence of ramps and sustained phases, followed by a spike, sharp drops, and a final 60-second pulse;
    \item \textbf{Oscillating}: a series of 30-second load bursts followed by 30 seconds of idle time, repeated four times;
    \item \textbf{Staircase}: a stepwise increase every 60 seconds;
    \item \textbf{Flash crowd}: a sudden spike to maximum load for 120 seconds, followed by a return to idle, repeated twice.
\end{itemize}

Figure~\ref{fig:load-shapes} shows the four load shapes used in the experiments.
Each load shape is executed with three metric configurations: Metrics Server at
a 60-second resolution, Metrics Server at a 15-second resolution, and \ourtool
with $I_{\min}=15$ and $I_{\max}=30$ at a one-second base step. In all three
configurations, the \ac{hpa} evaluates metrics every 15 seconds and emits
decisions based on an identical configuration: a target CPU usage of 30
millicores, a minimum of 1 and a maximum of 5 replicas, a scale-up rate of 2
pods every 30 seconds, and a scale-down stabilization window of 60 seconds. We
report the sampling ratio, the time between a load change and the first
same-direction change in the \ac{hpa}'s desired replica count (a
``transition''), and the number of upward and downward changes in that count. We
also keep track of when the \ac{hpa} does not react: if a phase change occurs
but the \ac{hpa} does not emit a corresponding change in the desired replica
count, we consider that transition missed.

\subsection{Results}
\label{subsec:k8s-results}

\begin{table}[t]
    \centering
    \footnotesize
    \renewcommand{\arraystretch}{1.10}
    \setlength{\tabcolsep}{2.5pt}
    \begin{tabular}{@{}l r r r r r@{}}
        \hline
        HPA       & $r\downarrow$                & \makecell{Scale-up (s)$\downarrow$\\{\tiny (detected/eligible)}} & \makecell{Scale-down (s)$\downarrow$\\{\tiny (detected/eligible)}} & \makecell{Up\\changes} & \makecell{Down\\changes} \\
        \hline
        \multicolumn{6}{@{}l}{\makecell[l]{Phased --- {\scriptsize multi-phase ramps, spike, drops, and pulse}}}                                                                                                                                               \\
        \hline
        $MS_{60}$ & $1.67\%$           & $56.9_{\pm3.1}$ $(30/40)$                                                  & $51.9_{\pm30.9}$ $(10/20)$                                                   & $3.0$                      & $2.4_{\pm0.5}$               \\
        $MS_{15}$ & $6.67\%$           & $44.2_{\pm3.6}$ $(30/30)$                                                  & $61.3_{\pm0.5}$ $(20/20)$                                                    & $3.3_{\pm0.5}$             & $4.0$                        \\
        \ourtoolshort      & $5.74_{\pm0.12}\%$ & $46.1_{\pm4.7}$ $(30/30)$                                                  & $61.4_{\pm0.4}$ $(20/20)$                                                    & $3.4_{\pm0.5}$             & $4.0$                        \\
        \hline
        \multicolumn{6}{@{}l}{\makecell[l]{Oscillating --- {\scriptsize 30s bursts, 30s idle, repeated 4 times}}}                                                                                                                                              \\
        \hline
        $MS_{60}$ & $1.67\%$           & $39.0_{\pm10.7}$ $(20/40)$                                                 & $106.2_{\pm0.2}$ $(10/30)$                                                   & $2.0$                      & $2.0$                        \\
        $MS_{15}$ & $6.67\%$           & $38.2_{\pm4.9}$ $(18/40)$                                                  & $72.6_{\pm5.8}$ $(10/29)$                                                    & $2.2_{\pm0.8}$             & $2.2_{\pm0.4}$               \\
        \ourtoolshort      & $5.97_{\pm0.10}\%$ & $45.0_{\pm2.2}$ $(20/30)$                                                  & $68.7_{\pm7.6}$ $(10/28)$                                                    & $2.0$                      & $2.5_{\pm0.5}$               \\
        \hline
        \multicolumn{6}{@{}l}{\makecell[l]{Staircase --- {\scriptsize stepwise increase every 60s}}}                                                                                                                                                           \\
        \hline
        $MS_{60}$ & $1.67\%$           & $65.5_{\pm0.1}$ $(30/50)$                                                  & $106.2_{\pm0.1}$ $(10/10)$                                                   & $3.0$                      & $1.0$                        \\
        $MS_{15}$ & $6.67\%$           & $27.5_{\pm1.1}$ $(39/49)$                                                  & $61.3_{\pm0.2}$ $(10/10)$                                                    & $3.9_{\pm0.3}$             & $2.0$                        \\
        \ourtoolshort      & $5.30_{\pm0.04}\%$ & $31.5_{\pm2.4}$ $(32/42)$                                                  & $61.2_{\pm0.2}$ $(10/10)$                                                    & $3.9_{\pm0.3}$             & $2.0$                        \\
        \hline
        \multicolumn{6}{@{}l}{\makecell[l]{Flash crowd --- {\scriptsize sudden spike to max load for 120s, return to idle, repeated twice}}}                                                                                                                   \\
        \hline
        $MS_{60}$ & $1.67\%$           & $78.1_{\pm12.7}$ $(20/20)$                                                 & $121.3_{\pm0.3}$ $(20/20)$                                                   & $3.0$                      & $2.0$                        \\
        $MS_{15}$ & $6.67\%$           & $52.2_{\pm16.6}$ $(20/20)$                                                 & $61.6_{\pm2.3}$ $(20/20)$                                                    & $3.3_{\pm0.7}$             & $4.0$                        \\
        \ourtoolshort      & $6.04_{\pm0.07}\%$ & $44.3_{\pm5.9}$ $(20/20)$                                                  & $62.1_{\pm2.4}$ $(20/20)$                                                    & $3.7_{\pm0.5}$             & $4.0$                        \\
        \hline
    \end{tabular}
    \caption{\ac{k8s} HPA results over ten repetitions. $MS_{60}$ and $MS_{15}$ use 60- and 15-second metric resolutions. Latencies are $\mu\pm\sigma$ across repetition-level means, with detected/eligible totals in parentheses; changes are $\mu\pm\sigma$ over repetitions. $\downarrow$: lower is better for sample ratio and conditional delay.}
    \label{tab:k8s-results}
\end{table}

Table~\ref{tab:k8s-results} reports the autoscaling results across the four load
shapes. \ourtool samples $5.30\%$--$6.04\%$ of the one-second reference stream,
selecting $9.4\%$--$20.5\%$ fewer metric updates than $MS_{15}$.
Compared with $MS_{15}$, \ourtool has higher conditional mean scale-up latency for phased,
oscillating, and staircase loads ($1.9$--$6.8$ seconds higher), but lower latency for
flash crowd ($7.9$ seconds lower). Scale-down latencies are similarly
workload-dependent, ranging from $3.9$ seconds lower to $0.5$ seconds higher.

These numbers are heavily influenced by the number of transitions: a transition
is eligible only when the HPA can move in the expected direction without
exceeding its replica bounds. Since each metric source produces a different
replica history, the transition sets differ. Under the oscillating load, for
example, \ourtool is already at the maximum before ten spikes and detects 20/30
eligible scale-ups, versus 18/40 for $MS_{15}$. In the phased load, $MS_{15}$
and \ourtool have already reached the maximum before the final pulse, making it
ineligible, and detect all 30 remaining scale-ups. $MS_{60}$ remains below the
maximum, but its stale 60-second metric prevents scaling, yielding 30 out of 40
possible scale-ups.

Nevertheless, the application-level performance remains similar across the three
\acp{hpa}. Throughput is similar ($\pm 0.6$ req./s) across phased, oscillating,
and staircase loads, while flash crowd shows a $3.5\%$ throughput improvement
for \ourtool over $MS_{15}$ and a $7.0\%$ improvement over $MS_{60}$. Failures
are always zero for phased and staircase. Relative to $MS_{15}$, \ourtool
increases failures/s from $0.343$ to $0.405$ on oscillating and decreases them
from $1.090$ to $0.861$ on flash crowd. Overall, \ourtool consistently
reduces selected metric updates, with small workload-dependent changes in scale-up
and scale-down latencies but without overall impacting the underlying
application.

\section{Limitations}
\label{sec:discussion}

Across the evaluation, \ourtool's behavior is ultimately constrained by what it
has had an opportunity to observe. Indeed, \ourtool can only react to values it
has already sampled. An event that begins and ends between two samples can
therefore be missed. The longest such gap is bounded by $I_{\max}$, so an
operator can reduce $I_{\max}$ when short events matter, at the cost of sampling
more often during calm periods. This only goes so far: if an event is shorter
than any practical polling interval, no polling-based sampler can guarantee that
it will be observed.

Highly irregular signals expose the same problem in a different way. \ourtool
increases urgency only after it samples evidence of change. On a rapidly changing
signal, some information can therefore be lost while the interval is still
shrinking, even if \ourtool eventually converges toward $I_{\min}$. Reducing
$I_{\max}$ shortens this reaction window, but cannot completely remove it. When the signal
changes faster than the sampler can react, there is little room for adaptive polling to save samples.  In these
situations, attempting to adapt starts doing more harm than good, and continuous collection or event-driven mechanisms become preferable.

\section{Conclusion}
\label{sec:conclusion}

\ourtool asks how far adaptive sampling can go using only the values already
observed from the monitored signal. The same controller can exploit
stable periods, redirect sampling effort toward change, and, when a signal
offers little exploitable structure, give up those savings rather than relying
on assumptions that no longer hold. This makes signal-driven adaptation
particularly attractive in shared monitoring deployments, where maintaining
and tuning workload-specific policies for many heterogeneous streams quickly
becomes impractical.

This design also opens a path toward system-level monitoring policies. Rather
than allowing each adaptive sampler to act independently, a global scheduler
could enforce a host-wide monitoring budget and use the urgency exposed by
\ourtool to decide where samples are most valuable. When several streams demand
attention simultaneously, such a scheduler could allocate sampling effort
across them explicitly instead of allowing their independent decisions to
exceed the available monitoring budget.

\bibliographystyle{ACM-Reference-Format}

\appendix

\end{document}